\documentclass[sigconf]{acmart}

\usepackage{amsmath}
\usepackage{enumitem}
\setlist[enumerate]{leftmargin=*, labelsep=0.5em, noitemsep}
\setlist[enumerate,1]{label=\arabic*)}
\setlist[enumerate,2]{label=\alph*)}
\setlist[enumerate,3]{label=\roman*)}
\setlist[enumerate,4]{label=\Alph*)}
\setlist[itemize]{leftmargin=*, labelsep=0.5em, noitemsep}

\AtBeginDocument{%
  \providecommand\BibTeX{{%
    \normalfont B\kern-0.5em{\scshape i\kern-0.25em b}\kern-0.8em\TeX}}}

\copyrightyear{2027}
\acmYear{2027}
\setcopyright{cc}
\setcctype{by}
\acmConference[CHI '27]{Proceedings of the 2027 CHI Conference on Human Factors in Computing Systems}{May 10--14, 2027}{Pittsburgh, PA, USA}
\acmBooktitle{Proceedings of the 2027 CHI Conference on Human Factors in Computing Systems (CHI '27), May 10--14, 2027, Pittsburgh, PA, USA}
\acmDOI{10.1145/3856830.3875856}
\acmISBN{979-8-4007-3071-9/2027/05}

\begin{document}

\title[Editable XRL]{Editable XRL: Toward Bidirectional Human--Agent Alignment of Rational Decision-Making with Markov Tree Explanations}

\author{Haoyang Chen}
\orcid{0000-0001-7342-0549}
\affiliation{
\department{Department of Computer Science}\institution{National University of Singapore}
\city{Singapore}
\country{Singapore}}
\email{chen\_haoyang@u.nus.edu}

\author{Thanh Vinh Vo}
\affiliation{
\institution{National University of Singapore}
\city{Singapore}
\country{Singapore}}
\email{votv@nus.edu.sg}

\author{Leong Tze Yun}
\affiliation{
\department{School of Computing}\institution{National University of Singapore}
\city{Singapore}
\country{Singapore}}
\email{leongty@nus.edu.sg}

\author{Brian Y Lim}
\authornote{Corresponding author}
\orcid{0000-0002-0543-2414}
\affiliation{
\department{Department of Computer Science}\institution{National University of Singapore}
\city{Singapore}
\country{Singapore}}
\email{brianlim@nus.edu.sg}

\renewcommand{\shortauthors}{Chen, Vo, Leong and Lim}

\begin{abstract}

  Explainable AI (XAI) aids understanding of AI, yet current methods target discriminative tasks (e.g., recognition) and are misaligned with agentic systems that perform rational decision-making.
  Inspired by operations research, we adopt an aligned \textbf{Markov decision tree} representation.
  Instead of splitting by features, it branches a decision over actions, examining their consequent values based on probabilities across states.
  A formative study validated this alignment and identified needs for user control.
  Thus, we developed \textbf{CoChoice} to enable users to \textit{Read} Markov tree explanations from an agentic model, \textit{Revise} probabilities and values to align the agent via supervised behavioral cloning, and \textit{Reinforce} the agent's action policy toward joint performance and human alignment.
  Summative evaluation showed CoChoice improved user understanding and alignment over manually editable and read-only XRL baselines.
  Stakeholder interviews highlighted useful opportunities across transportation, medicine, and cognitive modeling domains.
  This work establishes Editable XRL as a paradigm for bidirectional human-aligned agentic AI.

\end{abstract}



\maketitle
\section{Introduction}

AI systems are expanding beyond prediction to act as agents that pursue goals over time, with each decision potentially shaping subsequent outcomes and choices~\cite{Brehmer1992Dynamic}.
Reinforcement learning (RL) enables agents to learn from the consequences of their actions~\cite{sutton2018reinforcement}.
When an agent's decisions conflict with users' goals or knowledge, they can disrupt coordination and leave users to compensate for or override its behavior.
For lay users coordinating everyday tasks and domain experts bringing their own knowledge and assumptions, the need is to understand and guide an agent's decisions rather than debug its underlying model~\cite{Miller2019Explanation,liao2020questioning}.

Explainable AI (XAI) offers tools for inspecting and debugging AI systems, but many methods focus on discriminative predictions, explaining model outputs through input features~\cite{BarredoArrieta2020XAI}.
While useful for technical model analysis, such explanations may not readily support users who need to assess decisions through their own task knowledge rather than expertise in the underlying model.
Applied to RL, they can clarify which state features support an action without showing how its anticipated consequences compare with those of alternatives.
Understanding these decisions requires connecting alternative actions to their possible consequences and utilities~\cite{Simon1957AdministrativeBehavior}.
This gap motivates explainable reinforcement learning (XRL), which tailors explanations to agent decision-making~\cite{milani2024explainable}.

XRL broadens explanations to include an agent's action preferences~\cite{topin2019generation}, predicted consequences~\cite{madumal2020explainable}, and outcome values~\cite{juozapaitis2019explainable}.
However, these elements are not necessarily connected in a form that supports users' reasoning about an agent's decisions through their own knowledge and expectations.
Building on XAI research that aligns explanations with human perception~\cite{zhang2022towards} and domain reasoning~\cite{lim2025diagrammatization}, we propose \textbf{Markov decision trees} from operations research as a shared representation of rational choice.

Rational choice favors actions based on their anticipated consequences~\cite{Simon1957AdministrativeBehavior}, structured by decision analysis around alternatives, uncertainty, and utility~\cite{good1952rational,HowardAbbas2015}.
A Markov decision tree represents this reasoning through \textbf{Behavior} (action preferences), \textbf{Belief} (predicted consequences and their likelihoods), and \textbf{Benefit} (outcome values).
Our elicitation study compared the tree with discriminative XAI~\cite{breiman1984classification} and XRL~\cite{topin2019generation} explanations.
Participants found it more aligned with their reasoning, supporting decision inspection, misalignment detection, and targeted corrections.
This motivated its use as a shared basis for understanding and guiding agents.

Understanding an agent's reasoning supports one direction of human--agent alignment; the other requires ways to correct reasoning that conflicts with users' knowledge or goals.
Building on Editable XAI's use of explanations as a medium for correction~\cite{chen2026editable}, we introduce \textbf{CoChoice}, which implements \textbf{Editable XRL} through a Read--Revise--Reinforce workflow.
Users \textbf{Read} a Markov decision tree that represents rational decision-making by connecting alternative actions, predicted consequences, and their values, grounded in the Actor, World Model, and Critic.
They \textbf{Revise} these quantities through explanation edits, which translate into component-specific supervision: behavior cloning for the Actor~\cite{Osa2018ImitationLearning}, and supervised fitting for the World Model and Critic.
Users then \textbf{Reinforce} their corrections through adaptive learning that improves joint performance while retaining human guidance, allowing the agent to develop subsequent behavior without requiring tedious step-by-step corrections.
The tree is reconstructed from the adapted agent, enabling users to inspect how its reasoning and decisions have changed.

To examine how users with varied technical backgrounds could understand and guide an agent, we compared the complete CoChoice workflow (Reinforce) with Read and Revise baselines in a randomized between-subjects study with 39 participants in a shared workspace \textit{Overcooked}.
Read supported human accommodation, while Revise enabled targeted corrections that helped participants maintain their intended roles.
Reinforce extended guidance beyond the edited decisions while supporting high user understanding of the agent.
Compared with both baselines, the reinforced agent predicted participants' intentions more accurately and showed greater fulfillment of its complementary serving role.
To explore how domain expertise informs decision inspection and guidance, we conducted formative interviews with six stakeholders in transportation, medicine, and cognitive modeling.
Stakeholders identified misalignments, expressed corrections in domain terms, and specified evidence needed to support adaptation.
Together, these studies establish Editable XRL as a paradigm for bidirectional human-aligned agentic AI.

This paper makes the following contributions:
\begin{enumerate}
    \item An editable representation of rational choice, grounded in agent components and informed by an elicitation study, that uses a Markov decision tree to connect action alternatives, anticipated consequences, and values.
    \item CoChoice, a Read--Revise--Reinforce system that implements Editable XRL by translating explanation edits into supervision for the corresponding agent components and retaining this guidance during learning.
    \item Insights from a summative evaluation revealing how explanation, editing, and adaptive learning differently shape human accommodation, role alignment, and collaboration.
    \item Insights from stakeholder interviews into how domain knowledge informs inspection and correction, and what evidence is needed to support adaptation, across transportation, medicine, and cognitive modeling.
\end{enumerate}

\section{Related Work}\label{sec:related-work}

We situate Editable XRL across explainable reinforcement learning, interactive human--agent alignment, and interpretable decision structures.
These areas inform three aspects of our approach: how explanations support human reasoning, how corrections guide agent learning, and how decisions can be represented for inspection.

\subsection{Explainable AI for Reinforcement Learning}

XRL extends XAI to explain decisions shaped by delayed rewards and temporal dependencies~\cite{milani2024explainable,puiutta2020explainable,heuillet2021explainability}.
Methods adapted from discriminative XAI relate actions to input evidence through attribution~\cite{lundberg2017unified,sundararajan2017axiomatic,greydanus2018visualizing}, local surrogates and rules~\cite{ribeiro2016why,ribeiro2018anchors}, and counterfactuals~\cite{wachter2017counterfactual}.
Value abstractions~\cite{zahavy2016graying}, policy summaries~\cite{amir2018highlights}, and trajectory analysis~\cite{sequeira2020interestingness} reveal broader patterns in learned behavior.
For users coordinating with an agent, understanding its behavior means asking whether its anticipated consequences fit their goals.

Reward decomposition explains preferences through reward components~\cite{juozapaitis2019explainable}, contrastive explanations compare alternative consequences~\cite{waa2018contrastive}, and causal explanations relate actions to counterfactual outcomes~\cite{madumal2020explainable}.
These approaches highlight consequences and objectives, while human-centered XAI emphasizes making such accounts responsive to users' questions and context~\cite{liao2020questioning,ehsan2021expanding}.
Transparency alone does not ensure appropriate understanding~\cite{kaur2020interpreting} or reliance~\cite{bucinca2021trust}.
Alignment requires distinguishing disagreements about an agent's predictions from those about its valuations.

Editable XRL builds on this distinction by organizing explanations around rational choice.
CoChoice's Markov decision tree connects actions with possible consequences, their likelihoods, and their values.
Making this comparison editable allows users to identify and revise the expectations or valuations they dispute, turning an explanation of the agent's choices into a shared medium for understanding and guidance.

\subsection{Interactive Human--Agent Alignment}

Interactive machine learning (IML) lets users shape models through examples, corrections, and feature feedback~\cite{fails2003interactive,amershi2014power}.
Explanatory debugging and explanatory IML enable users to critique model reasoning~\cite{kulesza2015principles,teso2019explanatory}, while explanations and rules support feedback, knowledge contribution, and model adjustment~\cite{ghai2021explainable,daly2021user,guo2022building,piorkowski2023aimee}.
Editable XAI treats explanations as editable interfaces for bidirectional alignment~\cite{chen2026editable}.
Together, these approaches connect human understanding with model correction~\cite{shen2024towards,shen2025bidirectional}.
For sequential agents, this raises two challenges: representing disagreements about actions, anticipated consequences, and values, and carrying corrections beyond the decisions in which they were provided.

\begin{figure*}[t]
\centering
\includegraphics[width=0.95\textwidth]{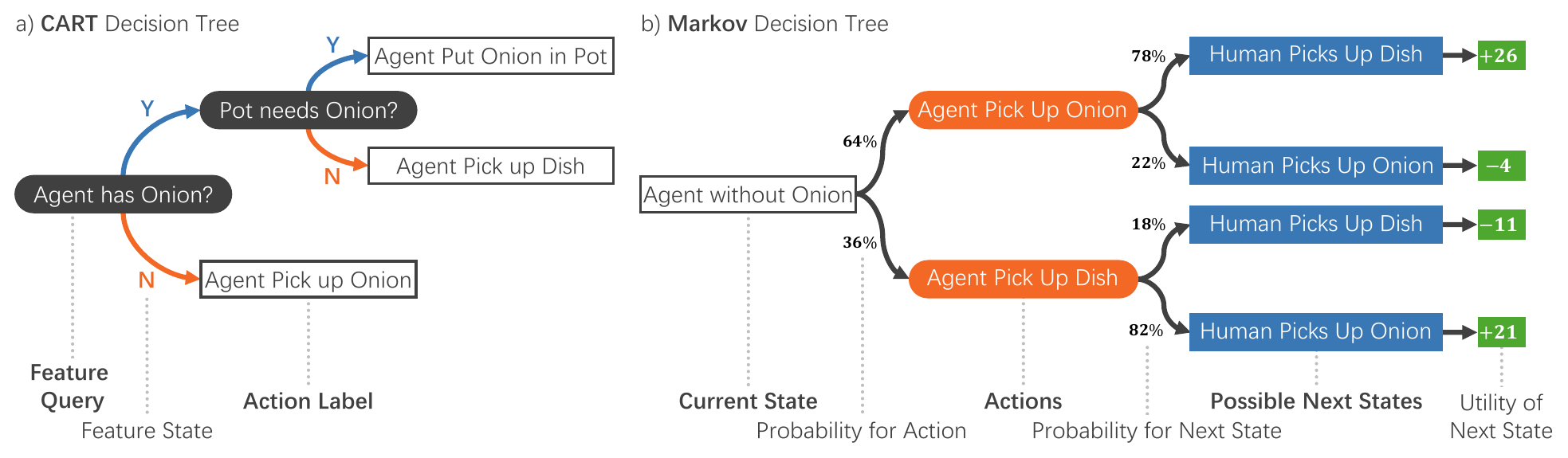}
\caption{Two explanations of an agent's choice in a cooperative cooking task.
(a) A Classification and Regression Tree (CART) follows yes/no feature conditions to an action label.
(b) A Markov decision tree connects agent actions (orange) to possible next states distinguished by human responses (blue).
The first probabilities indicate action selection; subsequent probabilities indicate human responses conditional on each action.
Utilities express how the agent values each outcome, with higher values preferred.}
\Description{Two trees are arranged side by side.
In panel a, the CART first asks whether the agent has an onion.
No leads to picking up an onion.
Yes leads to a second question: does the pot need an onion?
If yes, the agent puts the onion in the pot; if no, it picks up a dish.
In panel b, the Markov decision tree begins with an agent without an onion and branches to two actions: picking up an onion with probability 64 percent or picking up a dish with probability 36 percent.
After the agent picks up an onion, the human is predicted to pick up a dish with probability 78 percent, yielding an outcome utility of positive 26, or an onion with probability 22 percent, yielding negative 4.
After the agent picks up a dish, the human is predicted to pick up a dish with probability 18 percent, yielding an outcome utility of negative 11, or an onion with probability 82 percent, yielding positive 21.}
\label{fig:editable-xrl-concept}
\end{figure*}

In RL, human feedback guides reward and policy learning~\cite{kaufmann2023survey,retzlaff2024human}.
TAMER~\cite{knox2008tamer,knox2009interactively} and policy-shaping methods~\cite{griffith2013policy,macglashan2017interactive} use evaluative feedback, while preference-based RL and reinforcement learning from human feedback (RLHF) learn from rankings and trajectory comparisons~\cite{wirth2017survey,christiano2017deep}.
Related approaches incorporate demonstrations~\cite{ibarz2018reward} and improve feedback efficiency through replay relabeling~\cite{lee2021pebble}.
Natural language templates also structure guidance about actions, goals, and contextual conditions to direct exploration and reward shaping~\cite{cruz2021interactive}.
These methods enable policy adaptation through varied forms of human input.
However, preferring an action or trajectory does not itself specify whether the user disputes action selection, predicted consequences, or outcome values.

Editable XRL makes these distinctions actionable: rather than only prescribing actions, users can correct what the agent predicts and how it values the outcomes.
CoChoice translates edits to action preferences, predicted consequences, and values into supervision for the Actor, World Model, and Critic, respectively.
Reinforce combines adaptive learning with regularization toward these targets and weighted replay of edited transitions, carrying user guidance into later decisions without requiring repeated manual edits.

\subsection{Interpretable Structures for Rational Agent Reasoning}

Interpretable structures make decision logic accessible for inspection.
CART~\cite{breiman1984classification} and ID3~\cite{quinlan1986induction} map inputs to outputs through feature tests, while decision sets provide compact rules for prediction and description~\cite{lakkaraju2016interpretable}.
Such transparency is particularly relevant in high-stakes settings~\cite{rudin2019stop}.
In RL, interpretable approaches extract decision-tree policies~\cite{bastani2018verifiable}, learn programmatic policies~\cite{verma2018programmatically}, or optimize compact tree policies~\cite{vos2023optimal}.
These methods expose the rules governing decisions.
However, a rule for selecting an action does not itself provide an explicit comparison of alternative actions' possible consequences and values.

MDPs formalize state transitions and rewards~\cite{puterman1994markov}, while RL learns policies that maximize cumulative reward~\cite{sutton2018reinforcement}.
Influence diagrams connect choices to uncertainty and value~\cite{howard1984influence}, Dyna integrates learning and planning~\cite{sutton1991dyna}, and Monte Carlo tree search evaluates possible futures~\cite{kocsis2006bandit,browne2012survey}.
World-model agents learn latent dynamics~\cite{ha2018world}, plan from visual observations~\cite{hafner2019learning}, learn policies through imagined trajectories~\cite{hafner2020dream,hafner2025mastering}, or search over learned dynamics and reward predictions~\cite{schrittwieser2020mastering}.
Together, these methods connect choices to possible futures.
For end-user alignment, the challenge is to make agents' learned expectations and values inspectable and editable.

CoChoice uses a Markov decision tree as an editable explanation of a learned agent.
The tree is constructed from the Actor's action probabilities, the World Model's predicted consequences, and the Critic's values.
Each displayed quantity is linked to its source component, allowing users to inspect and correct the agent's learned expectations and preferences without requiring its underlying models to be intrinsically interpretable.

\section{Decision Tree Explanations for Discriminative and Rational Decision-Making}
\label{sec:decision-representations}

Discriminative models map input features to categories (classification) or numerical values (regression), using supervised or self-supervised learning~\cite{breiman1984classification, liu2021self}.
In contrast, agentic AI learns to choose actions by anticipating their outcomes and favoring those with higher expected utility.
Reinforcement learning (RL) operationalizes this rational decision-making by learning to maximize expected cumulative reward, the rewards anticipated over successive decisions~\cite{Simon1957AdministrativeBehavior,sutton2018reinforcement}.
We focus on explaining this latter form of decision-making for end-user personalization and alignment, helping lay users and domain experts assess an agent's choices in relation to their own goals and knowledge.

\subsection{Classification and Regression Trees (CART) for Discriminative AI Models}

A Classification and Regression Tree (CART) makes a prediction by following a sequence of \textbf{feature conditions}.
Starting at the root, it tests a condition, follows the corresponding branch, and repeats this process until a leaf provides the predicted label or value~\cite{breiman1984classification}.
In this example, the \textbf{class label} at a leaf represents an agent \textbf{action}.
In Fig.~\ref{fig:editable-xrl-concept}a, ``Agent has Onion?'' tests whether the agent is holding an onion.
The ``No'' branch leads to the action label ``Agent Pick up Onion.''
The ``Yes'' branch leads to another feature condition, ``Pot needs Onion?'', which distinguishes between putting the onion in the pot and picking up a dish.

CART is typically trained through supervised learning, using target labels or values supplied by measurements or human annotations.
When used to explain another AI model, it is trained on that model's predictions to approximately reproduce its input--output mapping, a process called \textit{distillation}.
For these end users, the feature-condition path shows which circumstances lead to an action, but does not explicitly compare alternative actions through their possible consequences and values.
The Markov decision tree introduced next makes this comparison explicit, helping users understand the agent's choices through the likelihood and desirability of their anticipated outcomes.

\subsection{Markov Decision Trees for Agentic Models}
\label{subsec:markovTree}

Reinforcement learning (RL) learns a \textit{policy}, or decision strategy, from the consequences of actions.
A reward function defines the task objective, and experience in a physical or simulated environment guides learning toward greater expected return.
Model-based approaches such as Dreamer also learn a World Model that predicts how actions change the current state and what rewards may follow.
Its simulated trajectories support training an Actor that selects actions and a Critic that estimates expected return~\cite{hafner2025mastering}.

Drawing on decision analysis and Markov decision processes, a \textit{Markov decision tree} represents alternative actions and their uncertain consequences.
Comparing consequences by likelihood and value reflects rational decision-making~\cite{good1952rational}.
Related models support comparisons of clinical interventions~\cite{sonnenberg1993markov}, infrastructure inspection and maintenance planning~\cite{morato2022optimal}, and power-network reconfiguration during extreme weather~\cite{wang2019markov}.

Beginning at the current state, the tree branches over available actions and the possible next states that may follow.
In Fig.~\ref{fig:editable-xrl-concept}b, an agent without an onion has two candidate \textbf{actions}: picking up an onion or a dish.
Their action-selection probabilities (64\% and 36\%, respectively) indicate how likely the agent is to choose each.
Each action branches into possible \textbf{consequences}, represented as next states that include the human's response.
After an onion pickup, the human may pick up a dish (78\%) or an onion (22\%); after a dish pickup, these conditional \textbf{probabilities} are 18\% and 82\%.
Each outcome's \textbf{value} (utility) expresses how desirable the agent estimates it to be: $+26$ and $-4$ for the onion branch, and $-11$ and $+21$ for the dish branch.
Weighting these values by the corresponding consequence probabilities gives an expected utility for comparing the actions.\looseness=-1

Whereas the CART in Fig.~\ref{fig:editable-xrl-concept}a links \textbf{feature conditions} to an \textbf{action label}, the Markov tree exposes how alternative actions compare through their anticipated consequences and values, following a familiar pattern of human reasoning: anticipating what may happen and judging which outcomes are preferable.
For end users, this makes the agent's expectations and valuations inspectable in terms of the task.
A user who prefers to collect onions can, for example, question the expectation that they will pick up a dish after the agent picks up an onion, or disagree with how that outcome is valued.
This supports personalization and alignment by helping users identify which expectations or valuations conflict with their goals and knowledge, without requiring expertise in the model.

We next conduct a formative elicitation study to examine how participants reason with the Markov decision tree alongside existing XAI and XRL explanations.

\section{Elicitation User Study}
\label{sec:elicitation-study}

To examine how end users reason about AI decisions, we recruited participants with varied technical backgrounds.
We compared CART, a policy graph, and a Markov decision tree for the same coordination decision to examine how each aligned with participants' reasoning.
We also elicited their needs for correcting and guiding agent behavior to inform Editable XRL's design.

\subsection{Method}
We describe the task and study setup, explanation forms, participants and procedure.

\subsubsection{Task and Study Setup}
\label{subsubsec:elicitation task}
Both the elicitation and summative studies used Overcooked, a shared workspace in which a human and an AI collaborate to prepare and deliver onion soup~\cite{Carroll2019Overcooked,Strouse2021Collaborating}.
The task involves interdependent activities, including collecting onions, cooking soup, obtaining dishes, and serving orders~\cite{zhao2022coordination}.
Effective collaboration requires complementary roles, as each partner's decisions affect the other's actions and the joint outcome~\cite{Salikutluk2024SituationalAutonomy}.

For the elicitation study, we focused on a coordination decision in which the AI chose between collecting an onion or a dish.
Participants considered this decision from the human partner's perspective, allowing us to examine their preferred division of labor and how different explanations supported their reasoning.

\subsubsection{Explanation Forms}
\begin{figure*}[t]
\centering
\includegraphics[width=0.9\textwidth]{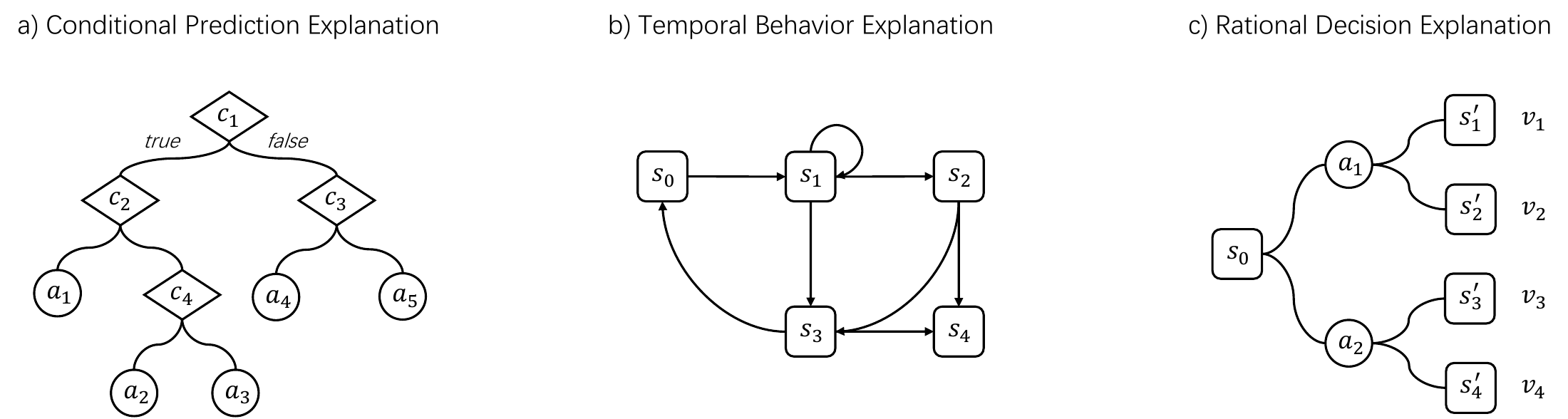}
\caption{
Three read-only explanation probes.
a) Conditional prediction: CART maps feature conditions ($c$) to action labels ($a$).
b) Temporal behavior: a policy graph shows state transitions ($s$), including loops and revisits.
c) Rational decision: a Markov decision tree connects the current state ($s_0$) to alternative actions ($a$), possible next states ($s'$), and values ($v$).
}
\Description{Three black-and-white diagrams arranged side by side.
Panel a contains diamond condition nodes and circular action leaves.
Condition c1 branches to c2 when true and c3 when false.
Condition c2 leads to action a1 or condition c4, which branches to actions a2 and a3.
Condition c3 branches to actions a4 and a5.
Panel b contains square state nodes connected by directed arrows.
State s0 leads to s1, which has a self-loop and transitions to s2 or s3.
State s2 leads to s3 or s4, while s3 leads back to s0 or onward to s4.
Panel c begins with square current-state node s0, which branches to circular action alternatives a1 and a2.
Action a1 leads to possible next states s1-prime and s2-prime, paired with values v1 and v2.
Action a2 leads to possible next states s3-prime and s4-prime, paired with values v3 and v4.}
\label{fig:elicitation-explanation-forms}
\end{figure*}

Following Section~\ref{sec:decision-representations}, the same coordination decision appeared in three forms (Figure~\ref{fig:elicitation-explanation-forms}).
The \textit{Conditional Prediction Explanation} used a CART to map current-state conditions to distributions over agent actions~\cite{breiman1984classification}.
The \textit{Temporal Behavior Explanation} used a Policy Graph to show behavioral states and transitions~\cite{topin2019generation}.
The \textit{Rational Decision Explanation} used a Markov decision tree to connect action alternatives with consequences, and values~\cite{sonnenberg1993markov,leong1998multiple}.

\subsubsection{Participants}
\label{subsubsec:elicitation participants}

We recruited 15 participants from a local university through its mailing list.
Eligible participants were adults aged 18 or older, with no prior experience in Overcooked, AI, or reinforcement learning required.
The sample comprised 6 male and 9 female participants aged 18--24 years (mean 20.9, SD 1.7), representing 13 academic majors, including Business Analytics, Life Sciences, Computer Science, Biomedical Engineering, and Statistics.
9 participants (60\%) reported prior familiarity with AI or machine learning, whereas 6 (40\%) did not.
8 participants (53\%) had previously played Overcooked, while 7 (47\%) had no prior experience with the game.
Participants received the local-currency equivalent of US\$16 as compensation.

\subsubsection{Study Procedure and Analysis}
\label{subsubsec:elicitation procedure}

The study followed four stages, with Stages 1, 2, and 4 shared across the studies:

\begin{enumerate}
    \item Introduction (5 min).
    Participants were briefed on the study background, objectives, and procedure, and provided informed consent for participation and recording.
    All studies received university ethics review board approval.

    \item Tutorial and Screening (5 min).
    Participants received task and explanation tutorial, followed by brief comprehension screening.

    \item Main Session (15 min).
    Participants examined an Overcooked coordination scenario and:
    \begin{enumerate}
        \item Described their preferred division of labor with the AI, specifying each partner's tasks and why.
        \item Inspected the same AI decision through three explanations in randomized order, describing the AI's reasoning, comparing it with their preferences, and identifying uncertainties, disagreements, and desired corrections.
        \item Compared how the explanations supported understanding, identifying misalignment, and expressing corrections.
    \end{enumerate}

    \item Demographics and Debrief (5 min).
    Participants completed a demographics questionnaire, reflected on their experience, and were debriefed.
    Compensation was provided where applicable.
\end{enumerate}

\subsection{Findings}

We qualitatively compared participants' accounts across the three explanation forms, examining recurring patterns in how they interpreted agent decisions, identified misalignment, and proposed corrections.
Three needs recurred across participants: understanding agent reasoning, expressing corrections, and guiding adaptation.

\subsubsection{Participants Preferred Markov Decision Tree for Rational Choice}

Participants compared the explanations by how they connected the AI's choices to human responses and the value of joint outcomes.
The CART showed action preferences without explaining their probabilities: E1 questioned \textit{``the logic behind the probability weights \ldots{} There should be some other factors as well.''}
The policy graph omitted the action consequences: E3 observed, \textit{``The human's action is not really accounted for \ldots{} it feels more like the AI is acting alone.''}

By contrast, E9 favored the Markov decision tree's \textbf{consequence-aware reasoning} \textit{``because it considers what I'll do also.''}
E2 emphasized \textbf{comparative value}: \textit{``it considers not only its own decision process, but also the human partner's decision in the explanation, and conditions the human action on its own action to obtain an overall value.''}
These accounts suggest that the Markov tree more closely matched how participants reasoned about collaboration: considering the agent's possible actions, anticipating their own responses, and comparing the resulting joint outcomes.
By connecting probabilities and values to these familiar task-level judgments, the representation supported reasoning about the agent's decisions without requiring knowledge of its underlying RL mechanisms.

\subsubsection{Participants Identified Misalignment and Proposed Corrections}
\label{sec:elicitation-role-preference}

Before inspecting the explanations, 13 of 15 participants preferred the onion-collection role, while two expressed no preference.
Across the three probes, participants sought both richer explanations and ways to guide agent behavior.
For the CART, E8 wanted an additional condition about whether the soup was ready; for the policy graph, E1 wanted to understand the costs of alternative decisions.

Using the Markov decision tree, participants identified disagreements with the agent's predictions and valuations and proposed targeted corrections.
E9 proposed adding spatial context into predicted consequences and values: \textit{``AI should consider how far am I to the objects around me, and how far the AI is to those around it also.
\ldots{} There is a need to change the consequence value, and also the percentage of how the AI assumes the human would choose.''}
E12 connected a revised prediction to a different action: \textit{``I think it should predict that the likelihood that I'll pick up onions should be higher.
\ldots{} [It should] decide to pick up the dish instead.''}
These accounts show how participants translated their task-level expectations into specific corrections to the agent's predicted consequences, probabilities, and values.

\subsubsection{Participants Expected Edits to Guide Adaptive Behavior}

Participants expected corrections to guide ongoing collaboration, not just the action shown in a single state.
They described \textbf{role continuation}: E11 expected the AI to carry its dish-handling role through to delivery, explaining, \textit{``Then I take three onions while it gets the plate ready.
After I put in the onions, it moves with the plate to the pot, waits for the soup to be ready, and then delivers it.''}

Participants also wanted \textbf{flexible adaptation} when collaboration departed from the expected pattern.
E4 stated, \textit{``if I happen to not pick up the onions when I'm supposed to, the blue AI should pick up the onions for me.''}
E14 emphasized responsiveness to the partner's actions and the immediate task: \textit{``It can be more flexible \ldots{} whichever task it is closer to, it can do first.
With two people, it should observe what I do and then make its decision, and our paths should not conflict.''}
Together, these accounts show that participants expected corrections to guide a broader division of work, sustaining intended roles while allowing the agent to adapt as collaboration evolved.

\subsection{Design Guidelines}
These findings motivate three design guidelines for Editable XRL:
\begin{enumerate}
    \item \textbf{Represent rational decision-making} by connecting each action to its possible consequences, and values so users can understand the reasoning process.
    Participants used these relations to compare outcomes and actions, validating the Markov tree's alignment with their rationale.
    \item \textbf{Make explanations editable} so revisions to explanations can guide the agent.
    Participants linked misaligned actions, anticipated outcomes, and consequence values to desired behavior changes.
    Edits should target the terms users disagree with and retain the decision context.
    \item \textbf{Enable adaptive behavior} by carrying corrections through the later decisions needed to complete a role, while allowing work to be redistributed as partners or tasks change.
    Participants expected both role continuation through serving and reciprocal adjustment, motivating learning across related decisions and contexts.
\end{enumerate}

\section{Technical Approach}\label{sec:approach}

\begin{figure}[t]
\centering
\includegraphics[width=0.95\linewidth]{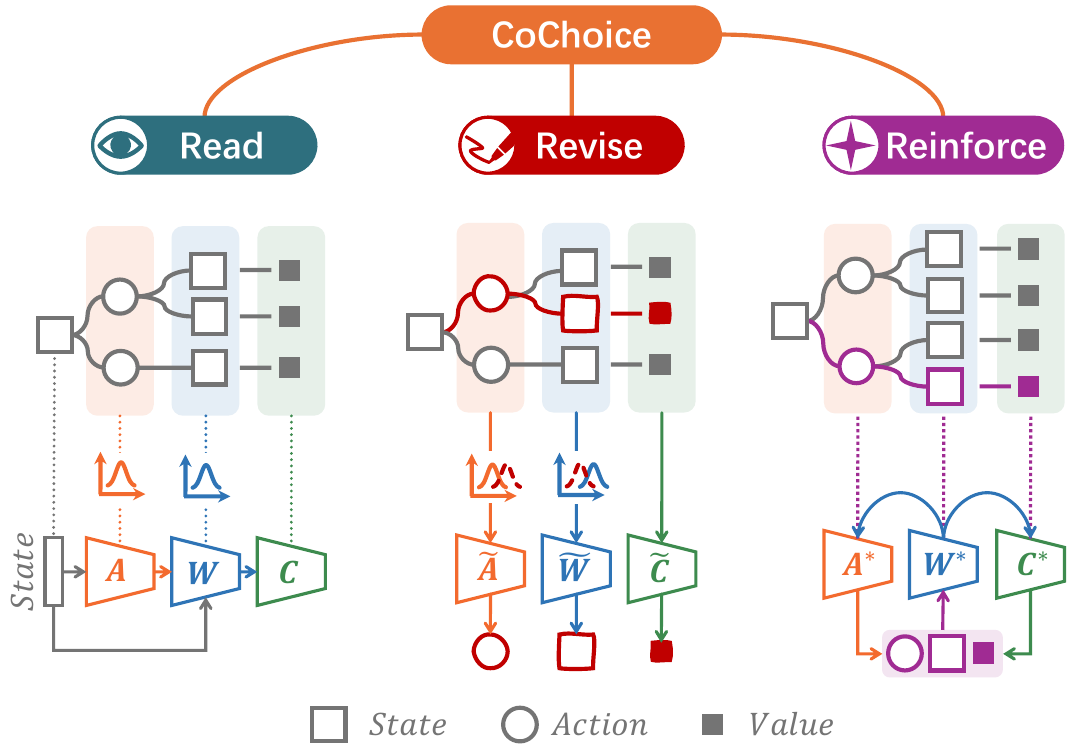}
\caption{CoChoice's Read--Revise--Reinforce workflow.
Users \textit{Read} a Markov decision tree connecting actions (Behavior), predicted consequences (Belief), and values (Benefit), grounded in the Actor ($A$, orange), World Model ($W$, blue), and Critic ($C$, green), respectively.
\textit{Revise} translates edits into targets (red) for the corresponding components; \textit{Reinforce} retains this guidance during adaptive training (purple) and reconstructs the tree.}
\Description{Three columns show the Read, Revise, and Reinforce stages beneath the CoChoice heading.
Each column places a Markov decision tree above the Actor, World Model, and Critic.
In Read, a current state branches into alternative actions, possible next states, and outcome values.
Shaded orange, blue, and green bands group the action, consequence, and value layers, with lines connecting them to the corresponding agent components.
Small plots depict action and consequence probability distributions.
In Revise, an action, a predicted next state, and its value are highlighted in red.
Arrows connect these edits to updated components marked with tildes and to their revised outputs.
In Reinforce, curved arrows connect the components during adaptive learning.
The components are marked with stars, and purple highlights adapted action, consequence, and value in the reconstructed tree.}
\label{fig:read-revise-reinforce}
\end{figure}

To operationalize these design guidelines, we propose CoChoice, which connects an agent's decision-making process with editable Markov decision tree explanations and human-guided adaptation (Figure~\ref{fig:read-revise-reinforce}).
CoChoice supports lay users and domain experts who bring everyday or domain-specific knowledge to assess and guide agent decisions.
Users are expected to reason about appropriate actions, plausible consequences, and desirable outcomes, rather than understand or debug the underlying RL models.
We develop our technical approach in four stages:

\begin{enumerate}
    \item \textbf{Agentic Prediction.}
    We first describe the underlying agent's three components: the Actor for choosing actions, the World Model for predicting their consequences, and the Critic for estimating their values.
    These provide the foundation for explaining rational decisions.

    \item \textbf{Read.}
    We organize these learned quantities into a Markov decision tree, allowing users to compare what the agent might do, what it expects to happen, and how it values the possible outcomes.

    \item \textbf{Revise.}
    Beyond understanding decisions, users can correct the agent's Behavior, Belief, and Benefit through explanation edits.
    These edits become learning targets for the corresponding agent components.

    \item \textbf{Reinforce.}
    A correction to one decision may express an intention that extends across subsequent decisions.
    We therefore enable adaptive agent learning to improve task performance while retaining human guidance, without requiring users to prescribe each subsequent action.
\end{enumerate}

% The following subsections detail the technical formulation of each stage.

\subsection{Agentic Prediction: Model-Based Reinforcement Learning}

We start with an agent trained via Model-Based Reinforcement Learning~\cite{m2023model}, which uses a learned model of the environment to simulate future interactions during training.
Specifically, we use DreamerV3~\cite{hafner2020dream,hafner2025mastering} with three jointly trained components: the \textit{Actor} $A$ to select actions given the current state, the \textit{World Model} $W$ to predict the consequences of those actions, and the \textit{Critic} $C$ to estimate the long-term value of resulting states.
In Overcooked, these components capture different aspects of the same decision: the Actor indicates whether the agent is more likely to collect an onion or a dish, the World Model predicts what may happen after either action, and the Critic estimates the value of the resulting situations.

To understand what the agent is likely to do, we examine the Actor $A$, which outputs a probability distribution over possible actions $a$ given the current state $s$:
\begin{equation}
    \pi(a \mid s) = A(s).
\end{equation}

To understand what the agent expects to happen, we examine the World Model $W$, which predicts the probability of each possible next state $s'$ following action $a$, together with the associated transition reward:
\begin{equation}
    \left(p(s'\mid s,a), r(s,a,s')\right) = W(s,a).
\end{equation}

To understand how the agent values these consequences, we examine the Critic $C$, which estimates the long-term value of each resulting state $s'$.
Combining the World Model's predicted consequences and rewards with the Critic's values allows us to estimate an action's expected return, accounting for both the likelihood and desirability of its possible outcomes:
\begin{equation}
    v(s') = C(s'), \qquad
    q(s,a) = \sum_{s'} p(s'\mid s,a)
    \left[r(s,a,s')+\gamma v(s')\right].
    \label{eq:consequence-weighted-benefit}
\end{equation}
where $\gamma$ is the discount factor controlling the contribution of future rewards.

Together, these outputs provide the action preferences, anticipated consequences, and outcome values used to construct the Markov decision tree explanation.

\subsection{Read: Explaining with Markov Tree}
\label{sec:approach-read}

CoChoice maps the learned decision quantities into three layers of a Markov decision tree: the Actor's action probabilities form \textbf{Behavior}, the World Model's predicted transitions form \textbf{Belief}, and the Critic's outcome values form \textbf{Benefit}.
Rooted in the current state, the tree connects these quantities to explain the agent's rational decision-making:

\begin{itemize}
    \item \textbf{Root ($N_0$):}
    The current state $s$, providing the context for the agent's possible actions.

    \item \textbf{Behavior ($E_1$, $N_1$):}
    The actions the agent may choose.
    Edges $E_1$ connect the root to candidate action nodes $N_1$, weighted by the Actor's selection probabilities $\pi(a\mid s)$.
    Each node represents an action $a\in\mathcal{A}$ and displays its expected utility $q(s,a)$, computed from the World Model and Critic.

    \item \textbf{Belief ($E_2$, $N_2$):}
    The consequences anticipated for each action.
    Edges $E_2$ connect each action node to possible next-state nodes $N_2$, weighted by the World Model's transition probabilities $p(s'\mid s,a)$.
    Each node represents a possible outcome state $s'$, making explicit how the agent expects different actions to affect subsequent states.

    \item \textbf{Benefit ($L_3$):}
    The value assigned to each outcome.
    Each leaf $L_3$ displays the expected long-term return $v(s')$ estimated by the Critic $C$.
    With predicted transitions and rewards, these values determine each action's expected utility.
\end{itemize}

\subsection{Revise: Guiding through User Editing}
\label{sec:approach-revise}

When users \textit{Revise} the explanation, each inline edit specifies how the agent's action preferences, expectations, or valuations should change in the displayed situation.
The edit becomes a target for the corresponding component, recorded with the context state $s$ and denoted with a tilde.
A fitting loss penalizes disagreement between the component's output and the edited target; minimizing this loss trains the component to reproduce the correction.
We use behavior cloning for the Actor~\cite{Osa2018ImitationLearning} and supervised fitting for the World Model and Critic.

\textbf{Behavior Revision (Actor):}
Users can increase or decrease an action's selection probability on a Behavior edge $E_1$.
This defines a target action distribution $\tilde{\pi}(a\mid s)$, redistributing the remaining probability proportionally among unedited actions to maintain normalization.
The Actor matches this distribution using categorical cross-entropy:

\begin{equation}
    \mathcal{L}_{\text{Actor}} =
    -\sum_{a\in\mathcal{A}}
    \tilde{\pi}(a\mid s)\log\pi(a\mid s).
\end{equation}

\textbf{Belief Revision (World Model):}
Users can revise the agent's predictions by editing an outcome's likelihood on a Belief edge $E_2$.
This defines a target transition distribution $\tilde{p}(s'\mid s,a)$, with the remaining probability redistributed among unedited outcomes.
The World Model is trained to predict these revised outcome probabilities using cross-entropy:
\begin{equation}
    \mathcal{L}_{\text{World}} =
    -\sum_{s'}
    \tilde{p}(s'\mid s,a)\log p(s'\mid s,a).
\end{equation}

\textbf{Benefit Revision (Critic):}
Users can revise how the agent values either an individual outcome or an action's expected consequences.
Editing a Benefit leaf $L_3$ defines a target value $\tilde{v}(s')$ for outcome state $s'$.
We train the Critic to match this valuation by minimizing mean squared error (MSE):
\begin{equation}
    \mathcal{L}_{\text{Critic}}^{(v)} =
    \left(v(s')-\tilde{v}(s')\right)^2.
\end{equation}

Alternatively, users can revise an action's expected utility at a Behavior node $N_1$, defining a target $\tilde{q}(s,a)$.
As shown in Equation~\ref{eq:consequence-weighted-benefit}, this value combines the World Model's predicted probabilities and rewards with the Critic's outcome values.
To preserve the predicted consequences, we keep the World Model fixed and update only the Critic by minimizing $\mathcal{L}_{\text{Critic}}^{(q)} = \left(q(s,a)-\tilde{q}(s,a)\right)^2$, with gradients passing through $v(s')$.

\subsection{Reinforce: Improving under User Constraints}
\label{sec:approach-reinforce}

A correction at one state can express guidance that extends across subsequent decisions.
CoChoice therefore lets users \textit{Reinforce} their edits through adaptive learning with model-based RL, starting from the revised agent $(\tilde{A},\tilde{W},\tilde{C})$, so it can learn related behavior without step-by-step human supervision.

To retain user guidance, we regularize training toward the edited targets $(\tilde{\pi},\tilde{p},\tilde{v},\tilde{q})$ at states $s\in S_{\text{User}}$.
Since human corrections may be uncertain or mistaken, we allow the four forms of guidance to contribute with different weights:
\begin{equation}
    \mathcal{L}_{\text{User}} =
    \alpha_{\pi}\mathcal{L}_{\text{Actor}} +
    \alpha_p\mathcal{L}_{\text{World}} +
    \alpha_v\mathcal{L}_{\text{Critic}}^{(v)} +
    \alpha_q\mathcal{L}_{\text{Critic}}^{(q)}.
    \label{eq:loss_user}
\end{equation}
The nonnegative coefficients respectively weight corrections to action probabilities, consequence probabilities, outcome values, and action values.
Smaller coefficients reduce the contribution of less certain guidance.
Adaptive training balances task learning with this weighted guidance:
\begin{equation}
    \mathcal{L}_{\text{total}} =
    \mathcal{L}_{\text{RL}} + \lambda\mathcal{L}_{\text{User}},
\end{equation}
where $\mathcal{L}_{\text{RL}}$ is the standard DreamerV3 objective~\cite{hafner2020dream,hafner2025mastering}, and $\lambda>0$ controls the strength of human guidance relative to task learning.

To keep edited contexts represented during adaptive learning, we resample edited transitions alongside newly generated experience using weighted replay~\cite{hester2018deep,gulcehre2020making}.
The World Model's imagined rollouts support learning beyond the edited states, while regularization toward the retained targets guides this adaptation.
After training, CoChoice reconstructs the Markov tree from the adapted agent, allowing users to inspect the effects of their guidance and reconsider or revise earlier corrections.
This continues the \textit{Read--Revise--Reinforce} cycle as needed.

\section{Summative Evaluation}
\label{sec:overcooked-study}

To evaluate CoChoice for lay users collaborating with an AI agent, we examined how adding editing and guided learning to explanations affects bidirectional understanding, role alignment, and collaboration.
We recruited participants with varied disciplinary backgrounds and prior AI and task experience to study whether end users could understand and guide an AI collaborator without expertise in its underlying models.
In a randomized between-subjects study with 39 participants in Overcooked~\cite{Carroll2019Overcooked}, we compared the full CoChoice workflow (Reinforce) with read-only (Read) and manually editable (Revise) baselines, using the same Markov decision tree representation.

\subsection{Method}

We describe the method of our experiment, including the experiment and task design, measurements, procedure, and recruited participants.

\subsubsection{Experiment Design}

The three conditions compared successive workflow capabilities: explanation, edit-based component updates, and adaptive training.
\begin{itemize}
    \item \textbf{Read}: Participants reviewed the Markov decision tree to identify misalignment but could not edit it.
    They then continued with the original agent.
    \item \textbf{Revise}: Participants read and edited the tree to express their preferred role division.
    The system converted their edits into component-targeted guidance and updated the corresponding agent components (Section~\ref{sec:approach-revise}).
    \item \textbf{Reinforce}: Participants completed the same Read and Revise stages.
    The agent then trained with the edit-derived targets retained as guidance (Section~\ref{sec:approach-reinforce}).
\end{itemize}

\begin{figure*}[t]
    \centering
    \includegraphics[width=0.9\textwidth]{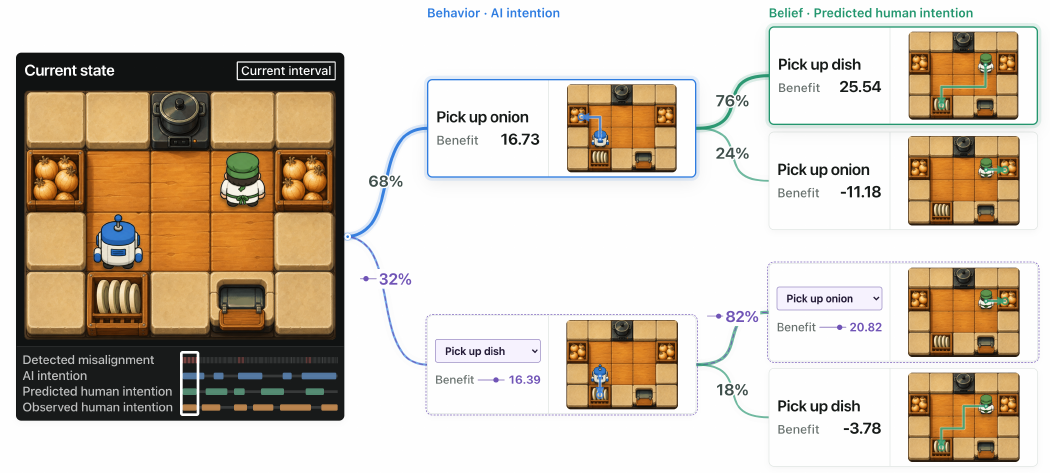}
    \caption{CoChoice explanation and editing interface in Overcooked.
    The tree connects the kitchen state at the selected timeline interval to candidate AI intentions (\textbf{Behavior}, blue) and predicted human intentions (\textbf{Belief}, green).
    Branch percentages indicate AI intention probabilities and human intention probabilities conditional on each AI intention.
    \textbf{Benefit} reports the estimated value of an intention or outcome, with higher values preferred.
    Purple outlines and controls mark editable branches, not completed revisions.}
    \Description{An Overcooked kitchen and interaction timeline appear on the left, with a branching explanation on the right.
    The blue robot represents the AI, and the green chef represents the human.
    The timeline shows flagged intervals and tracks AI intentions alongside predicted and observed human intentions.
    A white outline marks the selected interval.
    The tree branches into two AI intentions: picking up an onion with probability 68 percent and Benefit 16.73, or picking up a dish with probability 32 percent and Benefit 16.39.
    Each branches into two predicted human intentions.
    Conditional on the AI picking up an onion, the human is predicted to pick up a dish with probability 76 percent and Benefit 25.54, or an onion with probability 24 percent and Benefit negative 11.18.
    Conditional on the AI picking up a dish, the human is predicted to pick up an onion with probability 82 percent and Benefit 20.82, or a dish with probability 18 percent and Benefit negative 3.78.
    Miniature kitchen views illustrate the corresponding intentions with movement paths.
    Purple outlines, dropdown menus, and sliders identify editable intentions, probabilities, and values; they do not show a completed agent update.}
    \label{fig:overcooked-interface}
\end{figure*}

\subsubsection{Task Design}

Building on the Overcooked coordination task described in Section~\ref{subsubsec:elicitation task}, we based the role assignment on the onion-collection preference expressed by most elicitation participants (Section~\ref{sec:elicitation-role-preference}).
Participants were instructed to collect onions, while the AI was expected to collect dishes, pick up cooked soup, and deliver orders.
This division is consistent with role specialization in prior Overcooked research~\cite{zhao2022coordination}.
We held this division constant across conditions for controlled comparison, rather than tailoring roles to individual preferences.

To create a controlled role mismatch, we trained an agent through self-play, in which copies of the agent learned to collaborate in the same workspace~\cite{Carroll2019Overcooked}.
The resulting agent preferred collecting onions and expected its partner to serve, conflicting with the assigned roles~\cite{hafner2025mastering,loo2025efficient}.
This setup allowed us to examine whether participants could understand the agent's reasoning, communicate the specified role division, and coordinate with the resulting agent.
Appendix~\ref{app:implementation} provides implementation and training details.

\subsubsection{Measures}
\label{sec:experiment-measures}

We measured bidirectional understanding (U), behavioral alignment (A), collaboration performance (P), and subjective ratings (R).
Both partners pursue a shared task goal, regardless of their division of labor.
For both humans and AI, understanding a partner's strategy serves the same purpose: anticipating their intentions to guide one's own decisions.
We assess this reciprocal understanding through users' predictions of the agent's next actions, which inform their planning, and the World Model's predictions of human intentions, which inform the agent's learning and adaptation.
Behavioral alignment is assessed through role fulfillment, measuring whether each partner's actions follow the intended division of work.
Together, reciprocal understanding and role fulfillment capture how partners anticipate and coordinate their actions toward the shared goal, complemented by task performance, subjective ratings, and participants' accounts of coordination.
Following prior Overcooked work, a \textbf{high-level intention} is a task-level action, such as picking up an onion or serving soup, realized through primitive controls~\cite{Poppel2022Resonating}.
Appendices~\ref{app:overcooked-intention-construction}--\ref{app:component-edit-pattern} describe intention construction and how intention-level edits guide primitive actions.

\begin{enumerate}[labelwidth=1.6em, leftmargin=2.1em]
    \item[U1)] \textbf{User Understanding of AI}: Accuracy across 20 simulation trials in which participants predicted the agent's high-level intention from a given state, measuring their ability to anticipate its decisions.

    \item[U2)] \textbf{AI Understanding of User}: Prediction accuracy during collaboration, measuring the agent's ability to anticipate its partner's intentions.
    We mapped the World Model's predicted rollouts of participant behavior to high-level intentions and compared them with intentions derived from the participant's observed actions.

    \item[A3)] \textbf{User Role Fulfillment}: Proportion of the participant's observed intentions matching the assigned onion-collection role (picking up, holding, staging, or placing onions).

    \item[A4)] \textbf{AI Role Fulfillment}: Proportion of the agent's observed intentions matching the complementary serving role (picking up a dish, picking up cooked soup, or delivering soup).

    \item[P5)] \textbf{Steps per Delivery}: The interaction step at which the final successful delivery occurred, divided by the number of completed deliveries; lower values indicate fewer interaction steps per delivery.

    \item[P6)] \textbf{Deliveries}: Number of soups successfully delivered during human--agent collaboration.

    \item[P7)] \textbf{Score}: Cumulative team reward, comprising 20 points per completed soup delivery plus shaped rewards for intermediate progress, including placing ingredients in pots, useful dish pickups, and soup pickups~\cite{Carroll2019Overcooked,OvercookedAI}.

    \item[R8)] \textbf{Perceived Ratings}: Five 7-point Likert items ($-3$ = Strongly Disagree; $+3$ = Strongly Agree): \textquotedblleft{}I understood the AI's decisions\textquotedblright{}; \textquotedblleft{}The AI behaved as I expected\textquotedblright{}; \textquotedblleft{}Collaboration effectiveness\textquotedblright{}; \textquotedblleft{}I would need to adjust my strategy\textquotedblright{}; and \textquotedblleft{}I would need to adjust the AI's strategy\textquotedblright{}.
    The two strategy-adjustment items were reverse-coded so that higher values indicate less perceived need to adjust the participant's or the AI's strategy.
\end{enumerate}

\subsubsection{Study Procedure}
\label{sec:experiment-procedure}

The study followed the shared procedure described in Section \ref{subsubsec:elicitation procedure}, with the following Main Session:

\begin{enumerate}
    \item Baseline Assessment (10 min).
    Participants learned their assigned onion-collection role, predicted the AI's intentions across 20 cases (U1), and completed a collaborative episode of 120 steps with the initial misaligned agent.

    \item Explanation and Intervention (20 min).
    Participants reviewed their collaboration and inspected the Markov decision tree.
    Depending on their assigned condition:
    \begin{enumerate}
        \item Read: Inspected the explanation without editing.
        \item Revise: Edited Behavior, Belief, or Benefit to guide updates to the corresponding agent components.
        \item Reinforce: Completed the same revisions, followed by edit-guided training.
    \end{enumerate}

    \item Post-Intervention Assessment (10 min).
    Participants repeated the 20-case intention-prediction assessment and completed a second collaborative episode with their condition-specific agent.
    Both episodes recorded intention predictions, role fulfillment, and collaboration performance (U2--P7).

    \item Ratings and Reflection (5 min).
    Participants completed perceived ratings (R8) and a short interview about their understanding of the AI, collaboration experience, and desired adjustments.
\end{enumerate}

\subsubsection{Participants}

Following the same recruitment and eligibility criteria as the elicitation study (Section~\ref{subsubsec:elicitation participants}), we recruited a separate sample of 39 participants through the university mailing list and randomly assigned 13 to each condition.
The sample comprised 18 male and 21 female participants aged 18--30 years (mean 21.8, SD 2.2), representing 19 academic majors spanning computer science, engineering, business, life sciences, and quantitative finance, among others.
16 participants (41\%) reported prior familiarity with AI or machine learning, whereas 23 (59\%) did not.
20 participants (51\%) had previously played Overcooked, while 19 (49\%) had no prior experience.
Sessions took place via Zoom and lasted approximately one hour.
Participants received the local-currency equivalent of US\$16 as compensation.

\subsection{Qualitative Findings}\label{sec:overcooked-qualitative}

We qualitatively compared think-aloud and interview transcripts, interaction traces, and explanation edits across participants and conditions, identifying recurring patterns in how users understood, guided, and adapted to the agent.

\subsubsection{Understanding the Agent Supports Human Adaptation}

Participants used the Markov decision tree to connect the AI's actions with anticipated consequences and the values of outcomes.
They described how this explanation made the agent \textbf{more predictable} and supported \textbf{informed adaptation}.
Read07 explained, \textit{\textquotedblleft{}The explanation allows me to have a better expectation of what the AI is going to do \ldots{} I can respond accordingly by cooperating with the blue AI better.\textquotedblright{}}
Participants used the explanation not only to anticipate the AI's next move, but also to plan a complementary response.

Understanding an agent without being able to change it often required \textbf{human accommodation} to overcome the misalignment.
Read09 summarized this trade-off: \textit{\textquotedblleft{}Since I can't change the AI, maybe I can be more adaptable and choose the role which the AI isn't choosing.\textquotedblright{}}
Read04 similarly described changing roles to avoid competition: \textit{\textquotedblleft{}Since I know that it would be very stubborn on getting onions, I can change my strategy to focus more on dishes.\textquotedblright{}}
The read-only explanation helped participants work around the agent's misalignment, but left the burden of behavioral adjustment with them.

\subsubsection{Editing Communicates Coordination Intent}

Participants used numerical edits to communicate \textbf{coordination intent}, expressing desired directions of change rather than estimating objectively correct probabilities or values.
They revised all presented Behavior elements (52/52) to specify the AI's actions and most Belief elements (92/104) to express the human responses it should anticipate.
Reinforce09 described the role division: \textit{\textquotedblleft{}By this change, right, I want AI to understand that once they pick up the dish, I will pick up the onions so that we don't repeat each other.\textquotedblright{}}

Participants selectively edited Benefit (42/156) to express why a coordination pattern should be preferred.
Revise12 paired the role assignment \textit{\textquotedblleft{}You should be in charge of picking up dishes\textquotedblright{}} with an evaluative rationale: \textit{\textquotedblleft{}In this configuration, we are both more efficient, so you should value this action more.\textquotedblright{}}
Appendix~\ref{app:component-edit-pattern} details the component editing patterns.

In Revise, edits made misalignment \textbf{actionable at the targeted decision}, but did not consistently produce the broader role adaptation participants intended.
With only human guidance, the agent commonly picked up a dish as requested without continuing through soup collection and delivery.
Revise11 observed, \textit{\textquotedblleft{}Taking the plate was expected, but then not going to take the soup was not expected \ldots{} they just took the plate.\textquotedblright{}}

\subsubsection{Reinforce Extends Guidance beyond the Edited Decision}

In Reinforce, adaptive learning retained participants' edit-derived guidance, supporting \textbf{role continuation} across related decisions.
Once the agent chose the dish role, participants expected it to wait for, collect, and serve soup while they collected onions.
Reinforce11 described this complementary activity: \textit{\textquotedblleft{}it just focused on collecting plates so that \ldots{} you can focus on \ldots{} putting the onions in.\textquotedblright{}}

Participants revised the displayed decision rather than every downstream state, yet reported changes spanning the broader serving role.
Reinforce13 observed the complete sequence: \textit{\textquotedblleft{}It picked up the dish, picked up the soup, and served soup.
And then it did not try to pick up the onion.
And it stick to its job role.\textquotedblright{}}
They nevertheless considered an onion pickup possible: \textit{\textquotedblleft{}it might pick up the onion, but it did not happen.\textquotedblright{}}
These accounts illustrate how guidance can establish a coherent role across subsequent decisions without requiring rigid adherence to individual actions.

Reinforce08 described a sense of shared understanding: \textit{\textquotedblleft{}I think there is better understanding on both sides \ldots{} each person knows what their role is supposed to be and what the most likely course of action is.\textquotedblright{}}
Together, these accounts illustrate \textbf{bidirectional alignment}: users guide the agent's adaptation, while its learned behavior helps them anticipate and coordinate their own contributions.

\subsection{Quantitative Results}

We compared understanding, alignment, and collaboration across the three conditions.

\subsubsection{Statistical Analysis}

We analyzed individual U1 and U2 predictions as binary outcomes using separate binomial-logit generalized linear mixed models (GLMMs), and the remaining five objective measures (A3--P7) using linear mixed-effects models fitted by restricted maximum likelihood (REML).
All models included condition, measurement point, and their interaction as fixed effects, with participant random intercepts.
We also fitted models adjusting for gender, major, age, domain familiarity, and prior AI experience; none of these covariates was statistically significant, so we report models without them.
We applied a Bonferroni-based threshold of $p \leq .002$ to 21 pairwise contrasts across the seven objective measures.
All seven post-intervention omnibus condition tests also met this threshold.

\begin{figure}[t]
    \centering
    \includegraphics[width=0.95\linewidth]{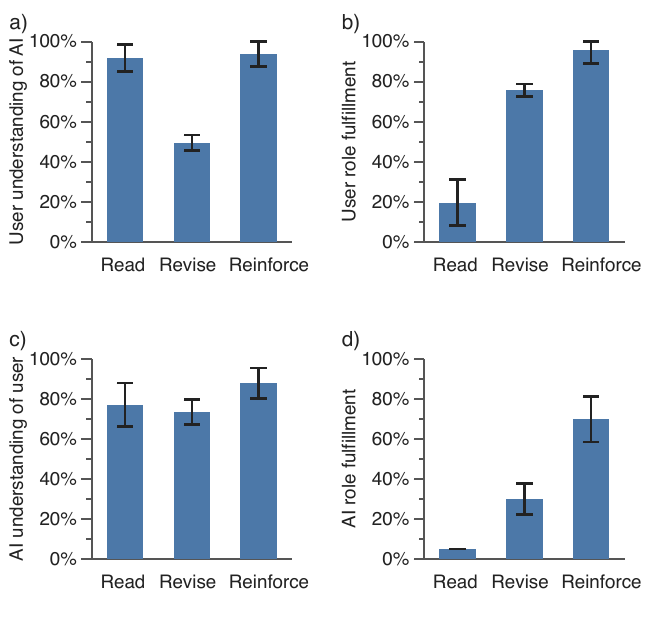}
    \caption{Understanding and role alignment across Read, Revise, and Reinforce: a) user understanding of AI, b) user role fulfillment, c) AI understanding of the user, and d) AI role fulfillment.}
    \Description{A two-by-two grid of bar charts compares Read, Revise, and Reinforce.
    In the top-left panel, user understanding of AI is high for Read and Reinforce and lower for Revise.
    In the top-right panel, user role fulfillment is lowest for Read, intermediate for Revise, and highest for Reinforce.
    In the bottom-left panel, Read and Revise have lower, closely spaced observed means for AI understanding of the user, while Reinforce is highest.
    In the bottom-right panel, AI role fulfillment is lowest for Read, higher for Revise, and highest for Reinforce.}
    \label{fig:bidirectional-alignment}
\end{figure}

\subsubsection{User Understanding and Intended-Role Preservation}
From a pre-explanation baseline of $M=55.4\%$, \textbf{user understanding of the AI} reached $M=93.8\%$ in Reinforce and $M=91.9\%$ in Read, both exceeding Revise ($M=49.6\%$; both $p<.001$; Fig.~\ref{fig:bidirectional-alignment}a).
From a baseline of $M=51.3\%$, \textbf{user role fulfillment} fell to $M=19.7\%$ in Read but rose to $M=75.8\%$ in Revise and $M=95.6\%$ in Reinforce (Fig.~\ref{fig:bidirectional-alignment}b); both exceeded Read (both $p<.001$).
Qualitative accounts concur: Read supported understanding but required human accommodation; Revise preserved the intended role but left the agent difficult to anticipate after local edits; Reinforce's adaptive learning combined high understanding and role fulfillment.

\subsubsection{AI Understanding and Complementary Role Fulfillment}
Starting with a base \textbf{AI understanding of human} at $M=54.5\%$, Reinforce showed greater improvement ($M=87.8\%$) than Read ($M=77.1\%$; $p=.0011$) and Revise ($M=73.4\%$; $p<.001$; Fig.~\ref{fig:bidirectional-alignment}c).
Read and Revise had close observed means.
\textbf{AI role fulfillment} shows whether this understanding translated into the intended division of labor.
Reinforce ($M=69.9\%$) exceeded Revise ($M=30.1\%$) and Read ($M=5.0\%$; all pairwise $p<.001$; Fig.~\ref{fig:bidirectional-alignment}d).
Revise corrected the edited action, whereas Reinforce combined stronger user understanding with adaptation across the collaboration.

\begin{figure*}[t]
    \centering
    \includegraphics[width=0.66\textwidth]{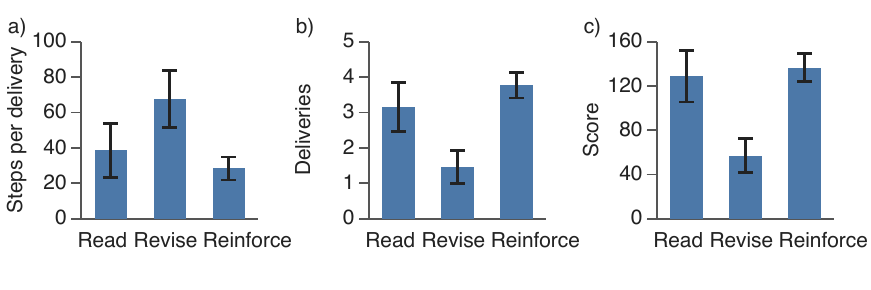}
    \caption{Collaboration performance after Read, Revise, and Reinforce: a) steps per soup delivery (lower is better), b) soups delivered, and c) team score, including rewards for deliveries and intermediate progress.}
    \Description{Three bar charts arranged horizontally compare Read, Revise, and Reinforce, in that order.
    Panel a shows mean steps per delivery of 38.61, 67.53, and 28.35.
    Panel b shows mean deliveries of 3.15, 1.46, and 3.77.
    Panel c shows mean team scores of 128.85, 57.08, and 136.46.
    Reinforce has the fewest steps per delivery and the highest observed delivery count and score, with Read intermediate on all three measures.
    Black whiskers indicate descriptive 95 percent confidence intervals.}
    \label{fig:coordination-performance}
\end{figure*}

\subsubsection{Task Performance and Bidirectional Role Alignment}
While all conditions started with a less effective collaboration before explanation ($M=83.88$), Reinforce required fewer steps per delivery than Revise ($M=28.35$ vs.\ $M=67.53$; $p<.001$), with Read intermediate ($M=38.61$; Fig.~\ref{fig:coordination-performance}a).
Reinforce and Read both showed high observed deliveries ($M=3.77$ vs.\ $M=3.15$) and scores ($M=136.46$ vs.\ $M=128.85$; Fig.~\ref{fig:coordination-performance}b--c).
Each exceeded Revise ($M=1.46$ deliveries; $M=57.08$ score; all $p<.001$).
Baseline output was $M=1.31$ deliveries and $M=58.51$ score.
The qualitative accounts contextualize these outcomes: Read involved human accommodation to the fixed agent, whereas Reinforce combined high task performance with intended-role fulfillment through adaptive learning beyond user's initial guidance in Revise.

\begin{figure}[t]
    \centering
    \includegraphics[width=0.8\linewidth]{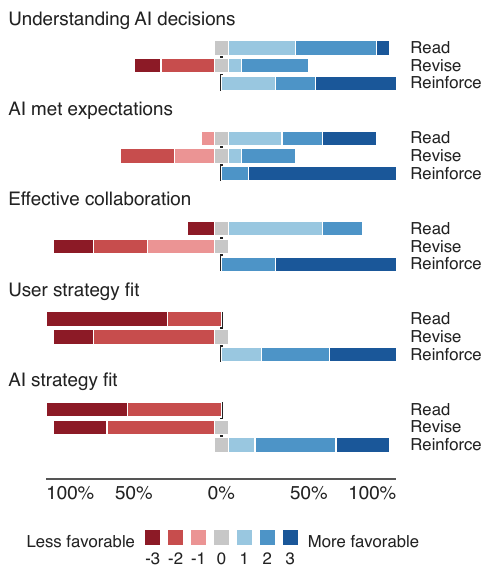}

    \caption{Participant ratings after Read, Revise, and Reinforce.
    Responses range from $-3$ to $+3$: unfavorable (red), neutral (gray), and favorable (blue).
    The two strategy-adjustment items are reverse-coded as strategy fit; higher ratings indicate less need for adjustment.}

    \Description{A diverging stacked bar chart shows five items: understanding AI decisions, AI meeting expectations, effective collaboration, user strategy fit, and AI strategy fit.
    Each item contains three bars ordered Read, Revise, and Reinforce from top to bottom.
    Unfavorable responses extend left, favorable responses extend right, and neutral responses are centered.
    All Reinforce participants give favorable ratings on the first four items; for AI strategy fit, 12 respond favorably and one is neutral.
    Read responses are mostly favorable for understanding, expected behavior, and collaboration, but all unfavorable for both strategy-fit items.
    Revise responses are mixed for understanding and expected behavior, with no favorable ratings for collaboration.
    For both strategy-fit items, 12 Revise participants respond unfavorably and one is neutral.}
    \label{fig:perceived-collaboration}
\end{figure}

\subsubsection{Perceived Ratings}

All 13 Reinforce participants agreed that they understood the AI's decisions, that it behaved as expected, and that collaboration was effective (Fig.~\ref{fig:perceived-collaboration}); corresponding rates were 92.3\%, 84.6\%, and 76.9\% for Read, and 46.2\%, 38.5\%, and 0\% for Revise.
For the two reverse-coded strategy-adjustment items, all Reinforce participants saw no need to change their own strategy, and 12 saw no need to adjust the AI's (one neutral).
By contrast, all 13 Read and 12 of 13 Revise participants indicated that both strategies required adjustment.
Overall, Reinforce combined perceived understanding, predictability, and effective collaboration with little perceived need for further adjustment.

\subsection{Summary of Results}

\textbf{Read} combined high understanding and task performance with human accommodation.
Participants could anticipate the fixed agent's behavior, but frequently departed from their role to maintain effective collaboration.
Understanding thus enabled coordination primarily through human adjustment, rather than changes in the agent's behavior.
\textbf{Revise} made targeted guidance actionable and supported greater user-role fulfillment than Read.
Participants expressed their intended division of work through edits to the tree's probabilities and values, translating task-level judgments into guidance for the agent.
However, correcting the agent's dish pickup did not consistently lead to soup collection and delivery, leaving its behavior difficult to anticipate and joint performance relatively low.
Participants expected their corrections to extend beyond the edited decision to the broader serving role, whereas supervised fitting primarily addressed the specified decision.
This mismatch between intended and learned adaptation helps explain Revise's lower user understanding despite its improved user-role fulfillment.
\textbf{Reinforce} combined high user understanding and task performance with agent adaptation.
By retaining user guidance during adaptive learning, the agent extended corrections across subsequent decisions, achieving the highest accuracy in predicting human intentions and fulfillment of both partners' intended roles.
Reinforce participants reported little need for further strategy adjustment.

\section{Formative Evaluation in Other Domains}
\label{sec:expert-interview}

Complementing the preceding user evaluations, we interviewed six domain-expert stakeholders using probes in transportation, medicine, and cognitive modeling to explore CoChoice across RL applications and architectures.
They used domain knowledge to inspect agent actions, predicted consequences, and values, propose corrections without requiring expertise in the underlying RL models, and identify domain-specific opportunities and requirements.

\subsection{Study Design}

We combined domain-specific probes with semi-structured interviews to elicit stakeholder requirements.

\subsubsection{Participants}

Using the same university mailing list as earlier studies, we recruited six stakeholders, two each in transportation, medicine, and cognitive modeling.
Eligibility required relevant research experience or advanced disciplinary training; AI expertise was not required.
In transportation, T1 researched traffic flow and mobility; T2 studied transportation prediction and fleet coordination.
In medicine, M1 researched physiological and neuroimaging data; M2 was a fourth-year medical student who rated his familiarity with sepsis treatment as 4/5.
In cognitive modeling, CM1 studied computational models of reasoning-strategy selection; CM2 researched human mental models of AI.

\begin{figure*}[t]
    \centering
    \includegraphics[width=\textwidth]{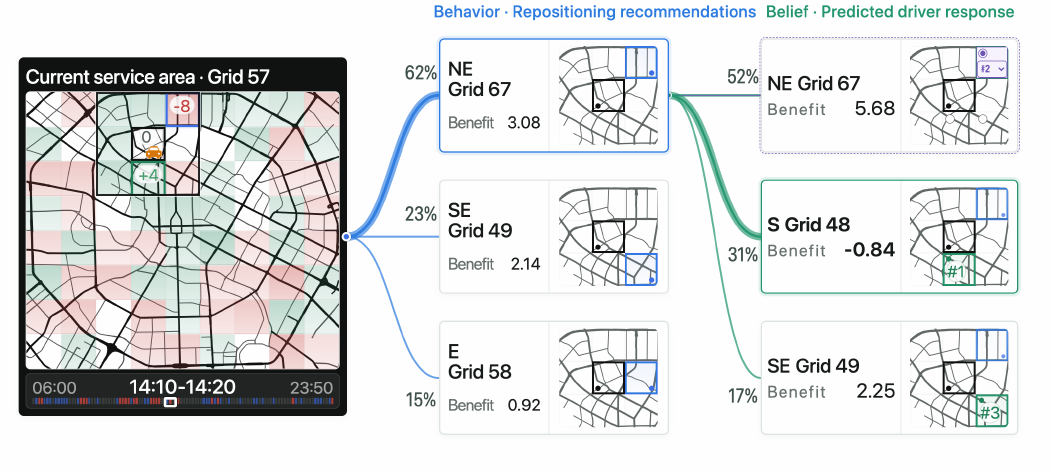}

    \caption{CoChoice probe for ride-hailing repositioning.
    \textbf{Behavior} (blue) shows recommended destinations; \textbf{Belief} (green) shows predicted driver responses.
    Percentages give selection and response probabilities; \textbf{Benefit} reflects supply--demand balance and driver satisfaction.
    Numbered ranks show driver preferences; the green outline marks the observed destination; purple marks editing.}

    \Description{A city map and timeline appear on the left, repositioning recommendations in the center, and predicted driver responses on the right.
    The vehicle is in Grid 57 during the selected interval, 14:10 to 14:20.
    The map contains red and green shading and signed numerical labels.
    Three recommendations are shown: northeast to Grid 67 with probability 62 percent and Benefit 3.08, southeast to Grid 49 with probability 23 percent and Benefit 2.14, and east to Grid 58 with probability 15 percent and Benefit 0.92.
    The highlighted recommendation to Grid 67 branches into three predicted driver destinations.
    Grid 67 has conditional probability 52 percent, Benefit 5.68, and preference rank 2.
    Grid 48 to the south has conditional probability 31 percent, Benefit negative 0.84, and preference rank 1.
    Grid 49 to the southeast has conditional probability 17 percent, Benefit 2.25, and preference rank 3.
    A green outline highlights Grid 48 as the observed destination in the replay.
    A purple dropdown allows editing the preference rank for Grid 67; the purple styling indicates an editing control rather than a completed model update.}
    \label{fig:irebalance-probe}
\end{figure*}

\subsubsection{Procedure}

Following the shared procedure, participants completed a 45--60-minute semi-structured Main Session:

\begin{enumerate}

    \item Elicitation (10 min).
    Participants described a domain-specific scenario and evidence needed to assess AI decisions.

    \item Explanation Inspection (15 min).
    Participants thought aloud while inspecting decisions, consequences, and values.

    \item Explanation Revision (15 min).
    Participants revised Behavior, Belief, or Benefit and explained their domain reasoning.

    \item Domain Adaptation (15 min).
    Participants discussed correction guided adaptation and identified domain needs.

\end{enumerate}

We qualitatively examined interview recordings, interaction traces, and edited artifacts across domains to identify requirements for inspection, correction, and adaptation.

\subsection{Transportation: Ride-Hailing Repositioning with Multi-Agent Reinforcement Learning}

Ride-hailing repositioning redistributes vehicles in response to changing demand.
Based on i-Rebalance~\cite{chen2024irebalance}, our probe connects candidate destinations to anticipated driver responses, supply--demand effects, and driver preference satisfaction for inspection and revision (Figure~\ref{fig:irebalance-probe}; Appendix~\ref{app:cross-domain-transportation}).

\subsubsection{Connecting Reposition Choices to Driver Responses and Fleet Outcomes}

Stakeholders examined how driver responses to repositioning recommendations affect supply--demand balance.
T1 noted that existing approaches often treat assignments as mandatory, while T2 highlighted traffic and expected income as factors overlooked by trajectory-based preference models.
T2 emphasized aligning recommendations with driver preferences: \textit{\textquotedblleft{}I would compare the driver's preferences across neighboring regions with the dispatch policy's probability distribution.
When the recommendation aligns with where the driver actually wants to go, the dispatch policy can operate much more effectively.\textquotedblright{}}
T2 also considered anticipated environmental changes when interpreting recommendations.

\subsubsection{Targeting Corrections to Reposition Choices, Preferences, and Responses}

Moving from interpretation to correction, T1 described checking whether driver preferences were accurately represented and reflected in dispatch decisions: \textit{\textquotedblleft{}The explanation helps identify where the model needs updating, I can redesign the relevant part of the algorithm.\textquotedblright{}}
T2 proposed first correcting inaccurate beliefs about the environment before reconsidering the resulting recommendation: \textit{\textquotedblleft{}After modifying this, we can revise the preceding blue action based on its more accurate understanding of the environment.\textquotedblright{}}
These accounts illustrate how the probe supported corrections to recommendations, preference ranks, and response rankings without requiring changes to network parameters.

\subsubsection{Extending Corrections to Crowd Management and Road Hazards}

Stakeholders considered targeted corrections beyond routine repositioning.
T2 proposed applying the approach to crowd management: \textit{\textquotedblleft{}After making an intervention, such as closing a road, I need to examine whether it produces the intended effect and revise the decision if it does not.\textquotedblright{}}
T1 emphasized its potential in unfamiliar deployment situations: \textit{\textquotedblleft{}A general model cannot cover every long-tail case during training.
When such cases appear in deployment, using this method for targeted correction would be especially helpful.\textquotedblright{}}

As a concrete example, T2 described a hypothetical autonomous driving case in which school bus behavior was absent from training data, suggesting that \textbf{Belief} branches could expose possible bus movements and collision risks to inform trajectory revision.
Together, these extensions emphasized the need to make domain-specific consequences and hazards explicit under changing traffic conditions, driver behavior, and unfamiliar situations.

\begin{figure*}[t]
    \centering
    \includegraphics[width=\textwidth]{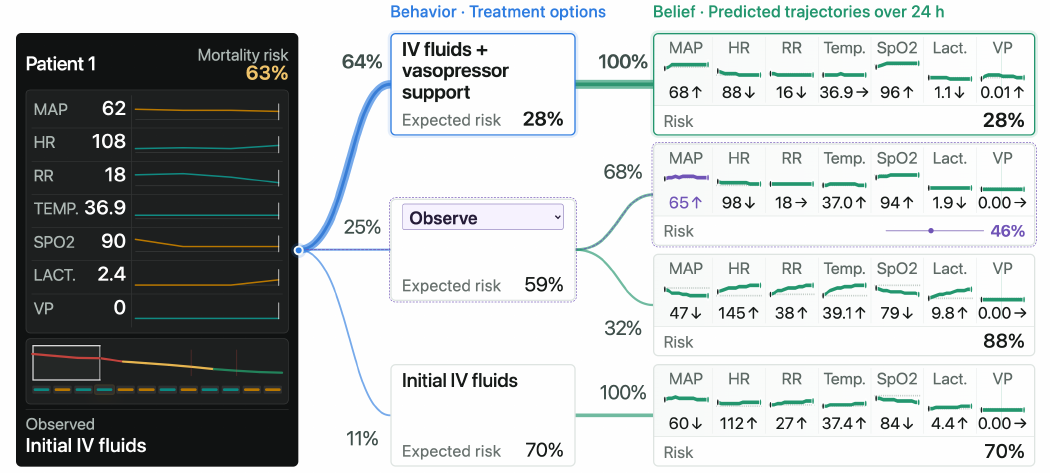}

    \caption{CoChoice's retrospective sepsis-treatment probe.
    \textbf{Behavior} (blue) shows treatments and selection probabilities; \textbf{Belief} (green) shows predicted 24-hour trajectories and conditional probabilities.
    \textbf{Benefit} shows mortality risk (lower preferred): expected risk for treatments and outcome risk for trajectories.
    Trajectory cards display predicted vital signs; purple marks editing controls.}

    \Description{Three columns connect a patient record to candidate treatments and predicted outcomes.
    The left panel shows Patient 1, a current mortality-risk estimate of 63 percent, recent measurements, and the recorded treatment, Initial IV fluids.
    The center presents three treatment options: IV fluids plus vasopressor support with selection probability 64 percent and expected risk 28 percent; Observe with selection probability 25 percent and expected risk 59 percent; and Initial IV fluids with selection probability 11 percent and expected risk 70 percent.
    On the right, IV fluids plus vasopressor support has one displayed trajectory branch labeled 100 percent, with mortality risk 28 percent.
    Observe branches into two trajectories with conditional probabilities of 68 and 32 percent and mortality risks of 46 and 88 percent, respectively.
    Initial IV fluids has one displayed trajectory branch labeled 100 percent, with mortality risk 70 percent.
    Each trajectory card contains miniature line plots, projected measurements, and arrows indicating directions of change.
    Purple controls mark the editable Observe treatment, a mean arterial pressure trajectory, and its associated risk estimate.
    These controls indicate opportunities for revision rather than completed agent updates.}
    \label{fig:mimic-probe}
\end{figure*}

\subsection{Medicine: Sepsis Treatment with Model-Based Planning}

Our retrospective probe of sepsis treatment uses de-identified MIMIC-IV records and the AI Clinician's fluid--vasopressor treatment space~\cite{johnson2023mimiciv,komorowski2018ai}, connecting treatment options to predicted 24-hour physiological trajectories and mortality risk for inspection and revision (Figure~\ref{fig:mimic-probe}; Appendix~\ref{app:cross-domain-medicine}).

\subsubsection{Connecting Treatment Choices to Predicted Physiological Trajectories}

M1 described comparing treatments through their predicted physiological effects.
For example, a physician expecting a gradual decrease in heart rate after treatment could check for that pattern in each predicted trajectory: \textit{\textquotedblleft{}If the predicted trajectory differs greatly from that expectation, this helps explain why that treatment is not their first choice; they can then inspect whether another treatment's predicted effect aligns better.\textquotedblright{}}
This account illustrated how anticipated consequences could clarify disagreement over a treatment recommendation.

Conversely, M2 said they might reconsider their initial treatment preference if the AI's predicted effects seemed reasonable: \textit{\textquotedblleft{}I would see what the AI proposes and expects, and if I think it's reasonable, I would consider using the AI system, even if it's different from what I think should be used.\textquotedblright{}}
M2 likened this process to physicians justifying different treatments through past cases and outcomes.
Together, these accounts positioned predicted physiological effects as a shared basis for questioning AI recommendations and reconsidering clinical choices.

\subsubsection{Targeting Corrections to Treatment Choices and Physiological Trends}

M2 revised \textbf{Behavior} by increasing the probability of initial IV fluids and vasopressor support over observation, while retaining the \textbf{Belief} trajectories because \textit{\textquotedblleft{}both of them are improvement trends.\textquotedblright{}}
M1 further emphasized that correcting predictions need not require precise numerical values: \textit{\textquotedblleft{}Physicians may know the trend or general direction of change without knowing the exact values.
If the trend is right, that may be sufficient.\textquotedblright{}}
These examples illustrate how stakeholders distinguished treatment preferences from predicted patient responses, directing corrections toward the relevant decision quantities.

\subsubsection{Extending Guidance to Longitudinal Disease Management}

Extending beyond acute treatment, M1 proposed inspecting and correcting longitudinal biomarker forecasts for Alzheimer's disease: \textit{\textquotedblleft{}If the system shows the biomarker trend, a physician can inspect how it changes over future years.
If it rises abnormally in one year and then falls back, they could correct that trajectory in the system.\textquotedblright{}}
M1 also emphasized the evidence supporting such forecasts: \textit{\textquotedblleft{}If it also shows supporting evidence, such as biomarker concentration, the prediction could be more convincing.\textquotedblright{}}

Longitudinal decisions also involve treatment timing and responses over time.
M1 highlighted the importance of comparing interventions with delayed benefits and drawbacks, including earlier versus later treatment: \textit{\textquotedblleft{}This is most applicable to conditions with multiple treatment options whose advantages and disadvantages do not appear immediately.\textquotedblright{}}
M2 emphasized that subsequent treatment decisions should also respond to the patient's observed condition: \textit{\textquotedblleft{}If the AI doesn't know how the patient was responding to the original treatment, how do we adjust the treatment based on that?\textquotedblright{}}
Together, these proposals emphasized evaluating delayed consequences and revising decisions as new evidence becomes available.

\begin{figure*}[t]
    \centering
    \includegraphics[width=0.94\textwidth]{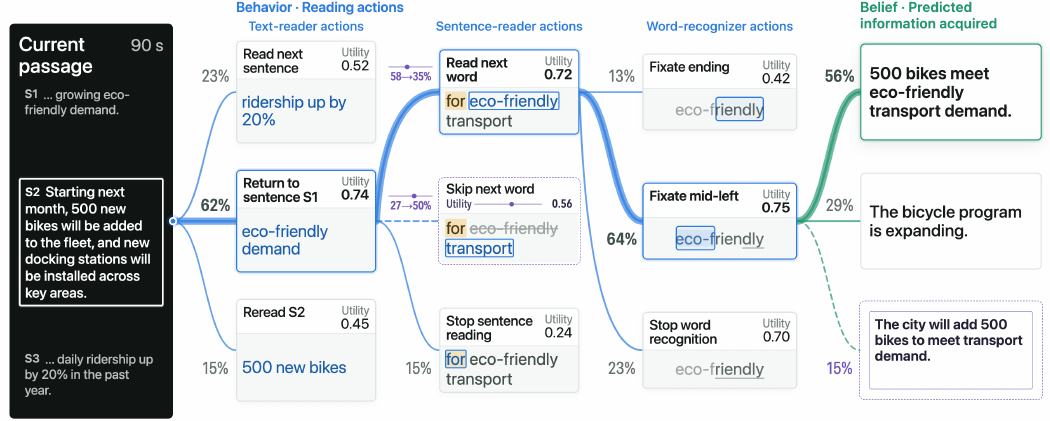}
    \caption{CoChoice probe for hierarchical reading.
    \textbf{Behavior} (blue) traces choices across text, sentence, and word controllers; \textbf{Belief} (green) shows the information predicted to be acquired along the highlighted route.
    Percentages indicate controller action probabilities or conditional outcome probabilities.
    \textbf{Benefit} is displayed as controller utility, with higher values preferred.
    Purple marks editing.}
    \Description{The interface connects a passage to three levels of reading decisions and their predicted information outcomes.
    The left panel highlights the current sentence and shows 90 seconds remaining.
    The text controller offers Read next with probability 23 percent, Regress to S1 with probability 62 percent, and Reread S2 with probability 15 percent.
    The highlighted route returns to sentence S1, reads the word eco-friendly through the sentence controller, and fixates its middle-left region through the word controller.
    Controller action cards display utilities.
    Purple annotations propose reducing the sentence controller's Read next probability from 58 to 35 percent and increasing Skip next from 27 to 50 percent; Stop remains at 15 percent.
    The Skip next utility, displayed as 0.56, is also editable.
    The highlighted fixation branches into three predicted information outcomes: 500 bikes meeting eco-friendly transport demand, with probability 56 percent; an expanding bicycle program, with probability 29 percent; and the city adding 500 bikes to meet transport demand, with probability 15 percent.
    The final information outcome appears in a purple editing field.
    The highlighted route remains visible alongside the proposed edits.}
    \label{fig:hierarchical-reading-probe}
\end{figure*}

\subsection{Cognitive Modeling: Reading Behavior with Hierarchical Reinforcement Learning}

Modeling reading requires hierarchical RL controllers to model how people allocate limited cognitive resources~\cite{bai2026hierarchical}.
Stakeholders inspect and revise reading decisions at the text, sentence, and word levels (Figure~\ref{fig:hierarchical-reading-probe}; Appendix~\ref{app:cross-domain-cognitive}).

\subsubsection{Connecting Reading Priorities to Word-Level Attention}

CM1 connected the controller hierarchy to human prioritization: \textit{\textquotedblleft{}It starts from the higher level and decides which chunk of information to look at.
It is very similar to how humans actually think: they read what they consider most important.\textquotedblright{}}
They noted that the expected value of information could vary with a reader's interests and preferences.
CM1 also valued the stepwise account: \textit{\textquotedblleft{}Instead of returning only a reward or state, it is scaffolded into different steps, and you can see how it behaves at each step.\textquotedblright{}}
The hierarchy thus helped trace how higher-level reading decisions led to particular word selections and fixations.
In Figure~\ref{fig:hierarchical-reading-probe}, the model returns to the first sentence, selects \textit{eco-friendly}, and fixates on the mid-left region of the word.

\subsubsection{Targeting Corrections to Specific Reading Controllers}

The hierarchy helped participants locate disagreements.
CM2 explained, \textit{\textquotedblleft{}This explanation lets you see the level at which the cognitive model does not match the user's choice.\textquotedblright{}}
CM1 traced the model's unexpected emphasis on \textit{eco-friendly} to the sentence reader, proposing an increase in the probability of \textit{skip next} to approximately 50\%, a reduction in \textit{read next}, and a revision to the associated utility.
CM1 explained the value of this targeted adjustment: \textit{\textquotedblleft{}We can easily find which step went wrong and adjust that step, rather than tuning an overall hyperparameter.\textquotedblright{}}
These proposed edits expressed a controller-specific behavioral hypothesis, identifying where modeled and expected choices diverged and how the reading process should change.

\subsubsection{Extending Model Revision to Sequential Cognitive Tasks}

CM2 envisioned extending this approach to other sequential cognitive processes: \textit{\textquotedblleft{}In any application involving sequential decision-making \ldots{} this gives you a way to look into what the user is expecting and how they are preparing now for that expectation.\textquotedblright{}}
They proposed organizing choices over time to distinguish disagreement with a current action from a mismatch in the model's long term expectations.
CM1 similarly saw potential for inspecting long horizon planning under changing conditions.
Participants also identified feature selection and visual attention as settings where stepwise inspection could help expose systematic model errors.

\subsection{Cross-Domain Takeaways}

We compared stakeholder accounts and edited explanations across domains to identify shared and domain-specific requirements for inspection, correction, and adaptation.
Across domains, the shared Behavior--Belief--Benefit structure helped stakeholders identify disagreements about the agent's choices, predicted consequences, and values using domain knowledge rather than expertise in the underlying RL models.
Their edits and proposed corrections addressed driver preferences and responses, treatment choices and physiological trends, and controller-level decisions and utilities.

While this structure provided a common basis for intervention, stakeholders emphasized the domain-specific evidence needed to assess corrections and guide subsequent decisions.
Transportation highlighted context-sensitive driver responses and explicit hazards.
Medicine emphasized observed treatment responses, interpretable clinical indicators, and clinically meaningful forecast precision.
Cognitive modeling called for behavioral evidence and theory linking controller-level choices to broader cognitive processes.
These findings suggest that editable rational explanations can share a common decision structure while grounding corrections in the knowledge and evidence specific to each domain.

\section{Discussion}
Editable XRL extends editable explanations beyond conditional rules~\cite{chen2026editable} to the structure of rational decisions: alternative actions, their action-conditioned consequences, and the values used to compare them.
The Markov decision tree brings these elements together, allowing users to inspect and revise the agent's decision rationale, guide subsequent learning, and examine the resulting adaptation.
We discuss its implications for sustained human--agent alignment, its scope across explanations and agent architectures, and its contributions beyond interactive XAI and human-in-the-loop RL.

\subsection{Collaboration for Bidirectional Alignment}

Bidirectional alignment involves both adapting AI to human requirements and enabling people to understand, critically assess, and collaborate with AI~\cite{shen2026position}.
The BiAlign agenda further frames alignment as an ongoing process of reciprocal adaptation grounded in human values~\cite{shen2026human}.
Our findings show how explanation, targeted correction, and adaptive learning support reciprocal alignment while keeping the resulting agent behavior inspectable.

\subsubsection{From Read to Revise to Reinforce: Sustaining Alignment}

The CoChoice workflow connects human understanding, targeted correction, and adaptive learning as complementary approaches to alignment.
\textbf{Read} enabled participants to anticipate the agent's decisions and adjust their own behavior, but left the agent's preferences unchanged.
A dish-pickup edit in Revise, for example, may express a broader serving intention that includes soup collection and delivery, rather than a preference for an isolated action.
\textbf{Revise}'s lower user understanding is consistent with the limits of local supervised correction: editing one action did not necessarily establish the intended role across subsequent decisions, which could require repeated manual corrections.
\textbf{Reinforce} addresses this limitation by retaining user guidance during adaptive learning, enabling the agent to develop related behavior without step-by-step supervision.

These findings suggest that alignment interfaces should distinguish expressing an intention from specifying every action needed to fulfill it.
Rather than treating edits as isolated behavioral instructions, systems can use them as guidance for broader adaptation, allowing users to direct collaboration without constant corrections.

\subsubsection{From Human Guidance to Informed Adaptation}

Participants used numerical edits to express desired directions of change in the agent's actions, expectations, and valuations, without needing objectively correct probabilities or values (Appendix~\ref{app:component-edit-pattern}).
Yet human guidance can be incomplete, inconsistent, or mistaken.
CoChoice supports reconsidering user corrections rather than treating them as unquestionable guidance: during Reinforce, the regularization weight $\lambda$ balances edited targets with task learning, while the reconstructed Markov tree allows users to inspect the adapted agent's predictions and values for further correction.
These mechanisms support review and refinement, although they do not automatically identify mistaken edits.
This extends Editable XAI's use of shared explanations for joint refinement~\cite{chen2026editable} and connects with recent work on verifiable, actionable feedback~\cite{sharma2026feedback}.

Future work could flag conflicting edits, compare adaptations through controlled task rollouts, and support reversal of undesirable changes.
Such evidence could help users reconsider their corrections, supporting human--AI deliberation, critical thinking, and appropriate reliance~\cite{ma2025towards,yizhou2026understanding,raees2026people}.
This matters because AI confidence and consensus can influence human judgments~\cite{li2025confidence,tsuchiya2026more}.
A key challenge is improving correction quality without excessive cognitive or interaction effort~\cite{reicherts2025ai}, while preserving users' control over their intended goals.\looseness=-1

\subsection{Editable Rationale: Scope and Generalization}

CoChoice implements Editable XRL through model-based reinforcement learning and Markov decision trees.
We discuss the grounding of rational decision explanations and their relationship to mechanistic interpretability, and extensions across agent architectures, visual representations, and language-based interaction.

\subsubsection{Beyond Discriminative Prediction to Rational Decision-Making}

Mechanistic interpretability examines neural features and computational circuits for model-level understanding and debugging~\cite{olah2020zoom,conmy2023towards,hanna2025circuit}.
CoChoice instead helps lay users and domain experts understand and guide rational decisions through task knowledge, without neural-level analysis.
Its Markov decision tree connects the Actor's action preferences, the World Model's predicted consequences, and the Critic's valuations into a shared explanation of rational choice.

Our fidelity audit compares the displayed probabilities and values with their source-component outputs after branch selection and intention grouping (Appendix~\ref{app:decision-system-fidelity}).
The results support the tree's grounding in the learned agent, while the user studies demonstrate its role in understanding and correction.

Mechanistic interpretability could also complement Editable XRL.
Sparse autoencoders (SAEs) can identify interpretable features within neural activations~\cite{huben2024sparse}, while circuit analysis investigates their computational relationships~\cite{conmy2023towards,hanna2025circuit}.
Research on model editing and activation steering further demonstrates the potential to modify model behavior through internal interventions~\cite{meng2022locating,rimsky2024steering}.
Future work could connect user edits of rational decision trees to causally identified neural features or circuits, enabling low level adaptation while preserving the decision-level interface.

The rational-decision structure is not tied to a particular model architecture or visualization, provided its decision quantities remain accessible.
Alternatives such as influence diagrams~\cite{howard1984influence} and state-transition models~\cite{leong1998multiple} could support different tasks and domain reasoning~\cite{vessey1991cognitive,engin2017information,lim2025diagrammatization} while retaining editable links to the agent.

\subsubsection{Beyond Model-Based RL to Diverse Agent Structures}

CoChoice grounds Behavior, Belief, and Benefit in Dreamer's Actor, World Model, and Critic~\cite{hafner2025mastering}.
For agents without an explicit World Model, an auxiliary model trained from observed transitions could provide an experience-grounded Belief layer~\cite{sutton1991dyna,topin2019generation,madumal2020explainable}.
Unlike Dreamer's World Model, this layer would explain inferred consequences rather than expose the agent's internal predictions.
Supporting the full workflow would require connecting corrections to this explanatory model with subsequent policy or value learning.

Language-based agent frameworks offer a complementary direction.
ReAct combines language reasoning with actions and observations~\cite{yao2022react}, while Reflexion uses verbal feedback to improve subsequent attempts~\cite{shinn2023reflexion}.
Although natural language is convenient for expressing intentions, prompt-based interaction can make it difficult to specify desired changes~\cite{subramonyam2024bridging}.
CHI research on direct manipulation demonstrates the benefits of more targeted control in LLM interactions~\cite{masson2024directgpt}.
For rational decisions, structured visual representations can further support comparing alternative actions, predicted consequences, and values, particularly when considering counterfactual choices~\cite{larkin1987diagram,lim2025diagrammatization}.
CoChoice's Markov decision tree makes these relationships explicit while allowing users to identify and correct the specific expectations or valuations they disagree with.\looseness=-1

Language interaction and structured visualization could therefore complement each other.
Recent work connects LLMs with explicit planning models~\cite{guan2023leveraging}, task-transition knowledge graphs~\cite{zhao2025structuthink}, and natural-language editing of visual knowledge graphs~\cite{shahriari2025natural}.
A future integration could translate ``I will collect onions; you handle serving'' into proposed Behavior, Belief, and Benefit edits.
Users could inspect these edits alongside alternative outcomes in the Markov tree, correct misinterpretations, guide adaptation through Reinforce, and review the reconstructed tree.
This would combine convenient prompting with inspectable control over rational decisions, without requiring users to formulate numerical edits or prescribe each subsequent action.

\subsection{Relation to Other XRL and RLHF Approaches}

We position Editable XRL relative to explanation methods and human-feedback approaches, focusing on how explanations identify targets for correction and how those corrections guide adaptation.

\subsubsection{From Explainable to Editable Reinforcement Learning}

Editable XRL builds on interactive and editable XAI, which use explanations for model understanding and correction~\cite{chen2026editable,shen2025bidirectional}.
Extending this approach from conditional predictions to rational decisions, Editable XRL connects action alternatives, anticipated consequences, and valuations as distinct targets for correction.
Users may agree with an agent's preferred action but dispute its predicted consequences, or accept its predictions while valuing outcomes differently.
CoChoice makes these disagreements actionable by translating edits to action preferences, predicted consequences, and values into supervision for the Actor, World Model, and Critic, respectively.
This connects what users disagree with in the explanation to what the agent subsequently learns.

Other XRL methods provide complementary perspectives.
Policy summaries characterize recurring behavior~\cite{amir2018highlights,topin2019generation}, while saliency and causal explanations help investigate individual decisions~\cite{greydanus2018visualizing,madumal2020explainable}.
These methods could complement Editable XRL by helping users identify decisions to inspect, investigate disagreements, and assess the effects of adaptation.
They support a broader shift from explaining agent behavior to informed human intervention~\cite{milani2024explainable,puiutta2020explainable}.

\subsubsection{From Human Feedback to Guided Adaptation}

IML and human-in-the-loop RL guide agents through feedback, demonstrations, and trajectory preferences~\cite{amershi2014power,knox2009interactively,ibarz2018reward,christiano2017deep,kaufmann2023survey}.
These signals express desired behavior but do not necessarily distinguish disagreements over action selection, predicted consequences, or outcome values~\cite{ng2000inverse,reddy2018you}.
Prior interactive RL supports structured interventions with editable explanation templates, to guide exploration and reward shaping through situation-specific policy patches~\cite{cruz2021interactive}.
Editable XRL goes beyond teaching an agent which action to choose: through rational explanations, users correct what the agent expects to happen and how it values the outcomes, shaping its reasoning in later decisions.
These corrections supervise the World Model and Critic, with action preference edits to the Actor, while Reinforce retains the guidance during adaptive learning.

The distinction also concerns the effort required to sustain corrections.
Local supervised editing can establish broader behavior through repeated intervention, but places the burden of specifying related decisions on users.
In our supplementary Revise-only experiment, 157--185 additional simulated corrections brought all ten runs close to the Reinforce reference in team score and AI-role fulfillment (Appendix~\ref{app:ReviseVSReinforce}).
Reinforce instead carries initial corrections into subsequent learning through target regularization and weighted replay, allowing the agent to develop related behavior without repeated step-by-step supervision.

Importantly, this benefit is not explained by additional RL training alone.
Under matched training budgets starting from the same post-Revise checkpoint, Reinforce achieved a higher mean team score over the first 54,000 rollout steps (132.56) than Continued RL (111.09) or human-informed Reward Shaping (112.66), alongside greater AI-role fulfillment (Appendix~\ref{app:CoChoiceVSRL}).
A further ablation without initial Revise fitting showed that additional training and reward shaping alone did not achieve comparable coordination within the evaluated budget.
Together, these comparisons support the complementary roles of targeted correction and guided adaptation: Revise establishes the intended direction, while Reinforce retains that guidance as the agent learns to fulfill it.

\section{Conclusion}

We introduced CoChoice, an instantiation of Editable XRL that makes agents' rational decision-making understandable and correctable.
Users Read a Markov decision tree connecting an agent's Behavior, Belief, and Benefit, Revise the explanation to guide corresponding model components, and Reinforce those corrections through adaptive learning.
Our elicitation study showed that the tree aligned with participants' reasoning about rational choices.
In the summative evaluation, Read supported understanding, Revise enabled targeted correction, and Reinforce extended human guidance across decisions, supporting bidirectional understanding, role alignment, and collaboration.
Cross-domain interviews illustrated how stakeholders applied domain knowledge to inspect and guide agent decisions in transportation, medicine, and cognitive modeling.
Together, these findings establish Editable XRL as a shared interface for understanding, correcting, and guiding rational agent decision-making toward bidirectional human--agent alignment.

\begin{acks}
This research is supported by the National Research Foundation, Singapore and Infocomm Media Development Authority under its Trust Tech Funding Initiative (Grant No. DTC\nobreakdash-RGC\nobreakdash-09).
Any opinions, findings and conclusions or recommendations expressed in this material are those of the author(s) and do not reflect the views of National Research Foundation, Singapore and Infocomm Media Development Authority.
\end{acks}

\bibliographystyle{ACM-Reference-Format}
\bibliography{reference}

%TC:ignore
\appendix

\section{Appendix}

\subsection{Implementation and Training Configuration}
\label{app:implementation}

We implemented CoChoice using DreamerV3~\cite{hafner2025mastering} on a workstation equipped with an NVIDIA H100 PCIe GPU and a 96-core AMD EPYC 9654 CPU.
In Overcooked, \textit{Revise} fine-tuned each affected component for 90 epochs with a batch size of 32 and a learning rate of $7\times10^{-5}$.
\textit{Reinforce} used a learning rate of $5\times10^{-5}$ for the Actor, World Model, and Critic.
Training comprised 20 cycles of 30 episodes, each lasting 180 environment steps, for a nominal budget of 108,000 steps.
We used a discount factor of $\gamma=0.97$, an entropy-regularization weight of 0.01, and the standard Overcooked reward.

To retain user guidance during \textit{Reinforce}, we assigned a coefficient of 1.0 to each component-specific edit loss, following the supervised loss weighting in Deep Q-learning from Demonstrations (DQfD)~\cite{hester2018deep}.
We also increased the replay exposure of edited transitions by sampling an edit-tagged record at each minibatch position with probability $1/32$, following the demonstration-mixture ratio evaluated in Recurrent Replay Distributed DQN from Demonstrations (R2D3)~\cite{gulcehre2020making}.
With a batch size of 32, this yielded one edit-derived record per minibatch in expectation.

We used OpenAI Codex to assist with implementing and debugging CoChoice's frontend code.
The authors specified the interface behavior, reviewed all Codex-assisted changes, and validated the complete participant workflow through end-to-end testing before the study.
Codex was not part of the deployed system and did not interact with participants.

\subsection{Constructing High-Level Intentions in Overcooked}
\label{app:overcooked-intention-construction}

In Overcooked, a single low-level action, such as moving one grid cell or interacting once, is often too narrow to express a collaborative intention such as serving soup.
To represent these intentions, we unroll the action--next-state relationship from Section~\ref{sec:approach-read} over $H$ future decisions.
Each path through the expanded tree, called a rollout, represents a sequence of agent actions and resulting states.
Rollouts that complete the same high-level task interaction are grouped into one intention, while those that do not complete a task interaction remain ungrouped.
As in the immediate decision tree, Behavior summarizes the action trajectory, Belief summarizes the corresponding state trajectory, and Benefit reports the expected return of the represented outcome.
This construction changes only how multiple steps are summarized in the explanation; it does not alter the agent.

\subsection{Applying Edits to High-Level Intentions}
\label{app:intention-projection}

A high-level intention summarizes multiple primitive decisions.
CoChoice retains the constituent rollouts of each displayed intention after branch selection, including the Actor choices, World Model predictions, and Critic evaluations used to construct it.
These records connect intention edits to the component targets defined in Section~\ref{sec:approach-revise}.
The notation $s$, $a$, and $s'$ refers to individual states, primitive actions, and next states, rather than whole intentions.

\paragraph{Intention probabilities.}
The displayed probability of an intention sums the probability contributions of its constituent rollouts.
For Belief, these probabilities are conditional on the parent AI intention.

For edits to existing intentions with nonzero probability, the requested probabilities determine the training weights of their constituent rollouts.
Edited intentions receive their specified probabilities, while the remaining represented mass is distributed among unedited siblings in proportion to their original probabilities.
Within each intention, the allocated weight is distributed among constituent rollouts proportionally to their original probability contributions.
These weights determine each rollout's contribution to supervision, rather than specifying its exact probability after training.

\paragraph{Behavior and Belief revision.}
For Behavior, the weighted records construct Actor targets $\tilde{\pi}(a\mid s)$.
At each recorded state $s$, we sum the weights of occurrences of each primitive action $a$ and normalize across the represented actions.
For Belief, the same procedure groups predicted next states at each recorded state--action context to construct $\tilde p(s'\mid s,a)$.
Repeated occurrences of the same component input contribute to the same target distribution.
The Actor and World Model fit these targets using the cross-entropy losses in Section~\ref{sec:approach-revise}.

An intention probability is therefore not copied to every primitive step.
For example, suppose two intentions share a deterministic first action and differ only at the following Actor decision.
Assigning 90\% to picking up a dish and 10\% to picking up an onion supports the shared action at 100\% and assigns 90\% and 10\% at the divergence.
More generally, each target depends on the weighted records reaching its component context.

\paragraph{Benefit revision.}
Benefit edits preserve the distinction between outcome-value targets $\tilde v(s')$ and action-value targets $\tilde q(s,a)$.
When a displayed node summarizes several rollouts, its requested value supervises their aggregate, using the same weighting as in Read.
The squared error is evaluated after aggregation, rather than assigning the edited value independently to every state along each rollout.

For action Benefit, the update passes through the constituent Critic estimates in Equation~\ref{eq:consequence-weighted-benefit}.
Probability weights, World Model predictions, and reward terms remain fixed during this Critic update.
Both forms of Benefit revision therefore retain the Critic fitting described in Section~\ref{sec:approach-revise}, without treating a value edit as a change to transition probabilities.

\paragraph{Fitting and reconstruction.}
The resulting targets provide supervised guidance, not an exact inverse of intention grouping.
Shared component inputs and changes during fitting can prevent the updated agent from reproducing every requested probability or value.
After Revise, CoChoice reconstructs the explanation from the updated agent rather than substituting the requested targets for its predictions.
These targets remain available during Reinforce through the user revision loss described in Section~\ref{sec:approach-reinforce}.

\begin{figure*}[t]
    \centering
    \includegraphics[width=0.9\textwidth]{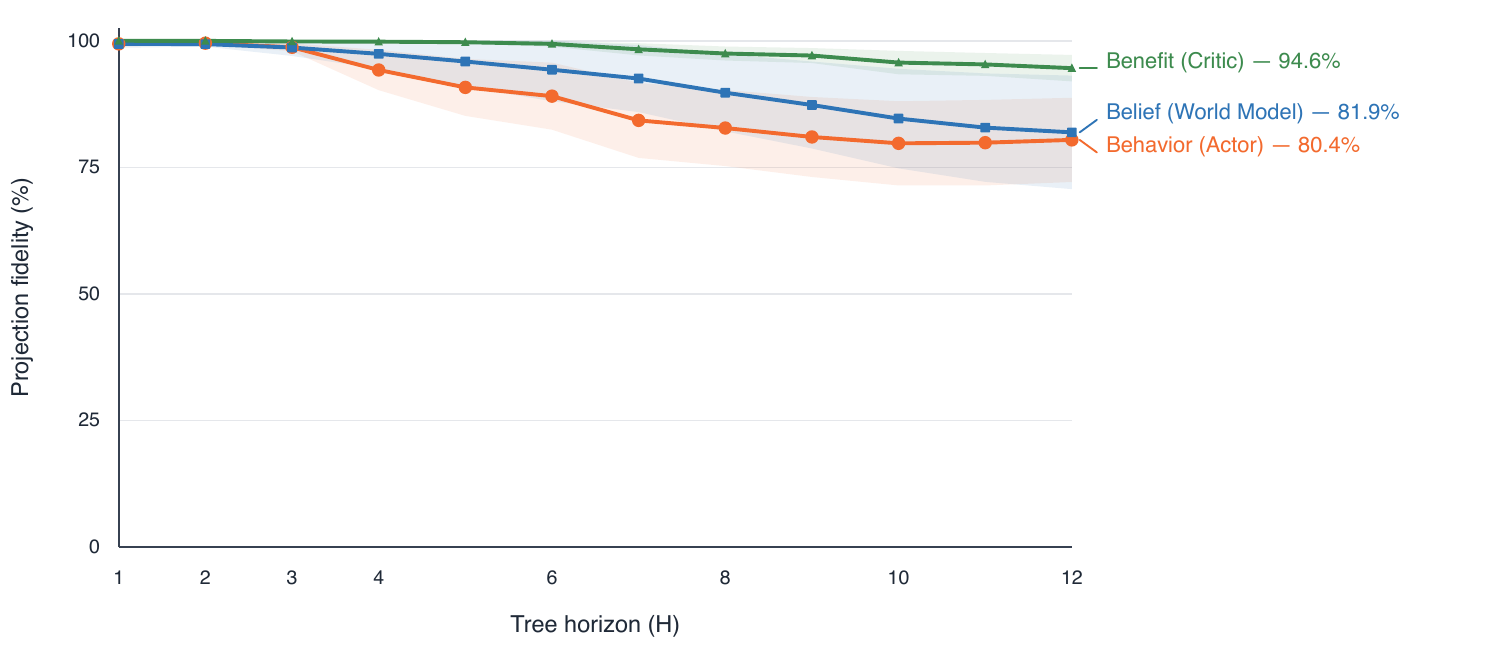}
    \caption{Explanation fidelity of the finite Markov tree across horizon $H$.
    Behavior and Belief measure source probability mass represented by matching actions or next states; Benefit measures Critic-value agreement among retained next states, normalized by the audit-wide value range.
    Lines and bands show means and pointwise 95\% Student-$t$ intervals across 20 fixed states.}
    \Description{A line chart shows Markov-tree explanation fidelity from rollout horizons 1 to 12.
    Behavior and Belief fidelity begin at 99.4 percent and reach 80.4 and 81.9 percent at horizon 12.
    Benefit fidelity begins at 100 percent and reaches 94.6 percent at horizon 12.}
    \label{fig:decision-system-fidelity}
\end{figure*}

\subsection{Markov-Tree Explanation Fidelity}
\label{app:decision-system-fidelity}

CoChoice constructs its Markov decision tree from the Actor's action probabilities, the World Model's predicted consequences, and the Critic's values, as defined in Section~\ref{sec:approach-read}.
These quantities come directly from the learned components.
However, the finite tree may omit less likely branches or group multiple rollouts into a single high-level intention.
Faithfulness concerns whether an explanation accurately represents its underlying system~\cite{jacovi2020faithfully}.
Following evaluations of explanatory trees against their source models~\cite{bastani2018verifiable}, we examine how these two operations affect the correspondence between the displayed explanation and the agent.

\paragraph{Audit Configuration.}
We constructed trees from a frozen agent at 20 fixed evaluation states, varying the rollout horizon from $H=1$ to $H=12$.
At each expanded state, we retained the three actions with the highest Actor probabilities.
For each action, we simulated all six partner actions, merged identical next states, and retained the three next states with the highest World Model probabilities.
Displayed probabilities preserved their original values, while action utility $q(s,a)$ was computed using the complete next-state distribution before branch selection.
Tree construction proceeded in probability order, with limits of 512 leaves and 1,000 expanded nodes.
Rollouts completing the same high-level task interaction were grouped into one intention; other rollouts remained ungrouped.

\paragraph{Behavior and Belief Fidelity.}
Behavior displays the Actor's action probabilities $\pi(a\mid s)$, while Belief displays the World Model's transition probabilities $p(s'\mid s,a)$.
Two operations can reduce their correspondence with the source components.
First, branch selection omits some low-probability actions or next states.
Second, intention grouping may represent a retained action or next state through another member of its group.
We measure fidelity as the proportion of source probability mass represented by matching entries in the displayed tree.

To account for how likely each branch is to occur, we weight its component probability by the source probability of reaching its parent.
For component $X\in\{A,W\}$, let $P_X^{\mathrm{all}}$ denote the total source probability mass across expanded nodes, and $P_X^{\mathrm{ret}}$ the mass preserved after branch selection.
Of the retained mass, $P_X^{\mathrm{match}}$ counts only branches whose displayed representatives match the source action or next state.

For evaluation state $s$ and horizon $H$, we define fidelity as
\begin{equation}
F_X(s,H)
=100\frac{P_X^{\mathrm{match}}}{P_X^{\mathrm{all}}}.
\label{eq:component-fidelity}
\end{equation}
This measure captures both sources of approximation.
Branch retention, $P_X^{\mathrm{ret}}/P_X^{\mathrm{all}}$, measures how much source probability mass survives selection, while representative agreement, $P_X^{\mathrm{match}}/P_X^{\mathrm{ret}}$, measures how much of that retained mass remains correctly represented after grouping.
Their product equals $F_X(s,H)/100$.
Because omitted probabilities are not redistributed, a fidelity of 100\% means that all source mass across the expanded nodes is represented by matching tree entries.

\paragraph{Benefit Fidelity.}
Benefit differs from Behavior and Belief because the Critic provides values rather than probabilities.
We therefore measure how closely the displayed values match the original Critic evaluations after intention grouping.

For each retained next state $u$ before grouping, let $v_u$ be its source Critic value, $w_u$ its probability of being reached, and $v_u^{\mathrm{disp}}$ the value displayed for its group.
The absolute difference $\lvert v_u-v_u^{\mathrm{disp}}\rvert$ measures the error introduced by grouping.
We weight this error by $w_u$ so that more likely outcomes contribute more to the measure.
To compare different horizons on a common scale, we normalize the weighted error by the Critic-value range observed across the entire audit.
Benefit fidelity is defined as
\begin{equation}
F_C(s,H)=100\left[
1-\frac{\sum_u w_u\lvert v_u-v_u^{\mathrm{disp}}\rvert}
{(v_{\max}-v_{\min})\sum_u w_u}
\right],
\label{eq:critic-fidelity}
\end{equation}
where the sum covers all retained next states before intention grouping.
Across the audited states, Critic values ranged from $v_{\min}=-18.5028$ to $v_{\max}=40.9685$, giving a range of 59.4713.
A score of 100\% indicates that grouping introduces no error in the displayed Critic values.
Thus, Behavior and Belief fidelity measure preserved probability mass, whereas Benefit fidelity measures agreement in outcome values.

\paragraph{Results.}
Figure~\ref{fig:decision-system-fidelity} reports mean fidelity across the 20 evaluation states at each horizon.
At $H=1$, the tree represented 99.4\% of Actor and 99.4\% of World Model probability mass through matching entries, while reproducing Critic values exactly.
Across horizons, branch selection retained at least 99.2\% of Actor mass and 99.3\% of World Model mass.
At $H=12$, Behavior and Belief fidelity remained at 80.4\% and 81.9\%, respectively.
Since branch selection preserved nearly all probability mass, most of this reduction arose from representing multiple rollouts through grouped intentions.
Benefit fidelity remained at 94.6\%, corresponding to a weighted Critic mean absolute error of 3.218, or 5.4\% of the observed value range.
These results show that the Markov tree closely reproduces the agent's component outputs for immediate decisions and preserves substantial correspondence across longer rollouts, with the principal approximation arising from high-level intention grouping.

\subsection{Component Editing Patterns}
\label{app:component-edit-pattern}

\begin{figure*}[t]
    \centering
    \includegraphics[width=0.5\linewidth]{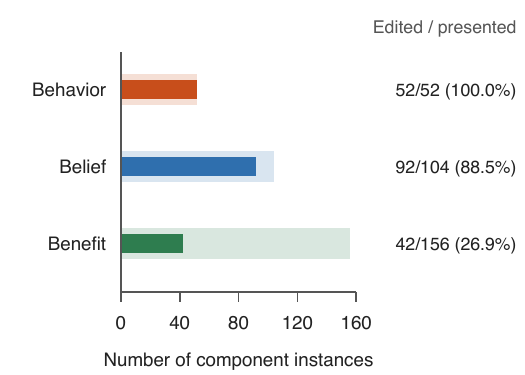}
    \caption{Markov-tree component instances presented and revised in the Revise and Reinforce conditions.
    Pale bars show all presented instances; solid overlays show revised instances.
    Labels report revised/presented counts and percentages.}
    \Description{Horizontal bars compare component instances presented and revised.
    Behavior: 52 of 52 (100\%); Belief: 92 of 104 (88.5\%); Benefit: 42 of 156 (26.9\%).
    Pale bars encode presented counts and solid colored overlays encode revised counts.}
    \label{fig:component-edit-pattern}
\end{figure*}

Figure~\ref{fig:component-edit-pattern} summarizes how participants used the three editable components of the Markov decision tree across the Revise and Reinforce conditions.
The numbers of presented instances differed because the trees contained different numbers of Behavior, Belief, and Benefit elements.
Participants revised every presented Behavior instance (52/52, 100\%) and most Belief instances (92/104, 88.5\%), despite both components requiring numerical probability adjustments.
Benefit was revised more selectively (42/156, 26.9\%), providing an additional means to express preferences over coordination outcomes.

These patterns show how participants translated their task-level judgments into numerical guidance.
As illustrated by their accounts in Section~\ref{sec:overcooked-qualitative}, Behavior edits expressed which actions the agent should favor, Belief edits specified which human responses it should anticipate, and Benefit edits conveyed which outcomes deserved greater value.
Importantly, these corrections did not require participants to determine objectively correct probabilities or utilities.
Instead, participants could express the direction and relative strength of their preferences through numerical adjustments, providing concrete learning targets for the corresponding agent components.
The extensive use of Behavior and Belief demonstrates that probability-based editing supported targeted guidance in practice, while selective Benefit edits complemented these corrections with outcome valuations.
Together, the three components enabled participants to communicate not only what the agent should do, but also what it should expect and value.

\subsection{Supplementary Comparisons}
\label{app:supplementary-comparisons}

We conducted two exploratory Overcooked simulations to examine Reinforce's contribution during continued training and the additional simulated guidance needed for Revise to approach a fixed Reinforce reference.
Evaluation used 120-step games with four scripted onion-collection partners and 20 evaluation seeds.
We measured native team score, excluding additional training bonuses, and AI-role fulfillment, the proportion of committed AI intentions assigned to dish pickup, soup pickup, or delivery.

\begin{figure*}[t]
    \centering
    \includegraphics[width=0.6\linewidth]{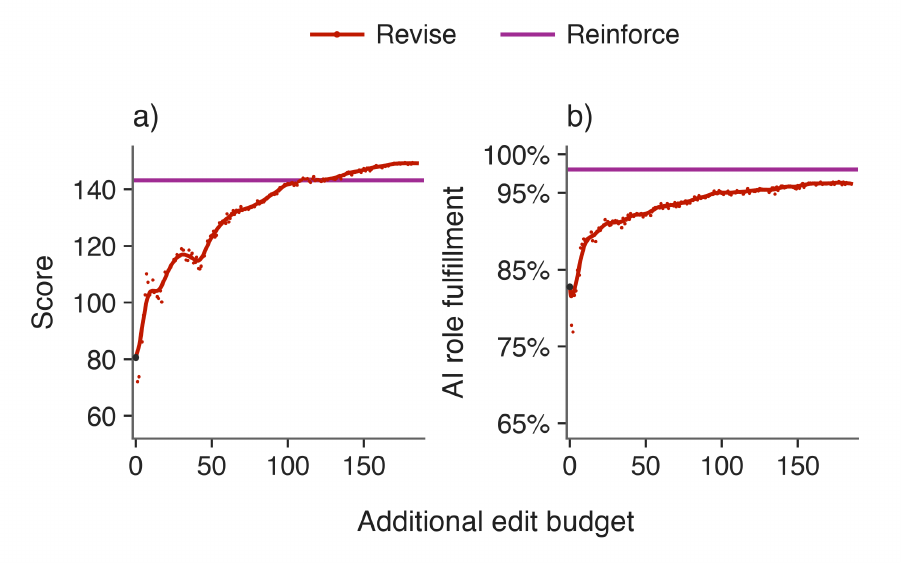}
    \caption{Revise performance under increasing additional edit budgets.
    Points summarize ten randomized simulated editing runs, and curves show smoothed trends.
    Horizontal lines show the fixed Reinforce reference.}
    \Description{Two panels show team score (a) and AI role fulfillment (b) as the number of additional simulated edits increases.
    Red points and a smoothed curve show Revise, and black points mark its starting values.
    Horizontal purple lines show the fixed Reinforce reference.
    Revise's score rises from about 80 to 149, above the Reinforce reference of 143.
    AI role fulfillment rises from about 83 to 96 percent, approaching the reference of 98 percent.}
    \label{fig:supp-revise}
\end{figure*}

\subsubsection{Revise with Additional Corrections}
\label{app:ReviseVSReinforce}

We examined whether additional supervised guidance could extend Revise's incomplete serving-role adaptation.
Ten randomized runs received simulated corrections generated by a serving demonstrator.
Each correction supplied up to six short demonstration clips, and the Actor was refit from a common pre-Revise initialization using the demonstrations.
Training followed the supervised Revise settings in Appendix~\ref{app:implementation}, without Reinforce.
Each Revise policy was evaluated in 1,600 games against a fixed reference Reinforce actor.

We considered Revise close to Reinforce when it reached at least 95\% of the reference score and came within five percentage points of its role fulfillment.
All ten final policies met both criteria after 157--185 additional simulated corrections ($M=175.3$).
Their mean score reached 149.17 versus 143.18 for Reinforce, with slightly lower role fulfillment (96.19\% versus 98.06\%).
Figure~\ref{fig:supp-revise} shows performance across increasing correction budgets.

These results demonstrate that Revise, as a form of interactive machine learning, can achieve strong coordination through sufficient human corrections.
However, this requires extensive manual guidance across related decisions.
Reinforce addresses this burden by retaining the initial corrections during adaptive learning, enabling the agent to develop subsequent behavior without requiring users to edit each decision.

\begin{figure*}[t]
    \centering
    \includegraphics[width=0.6\linewidth]{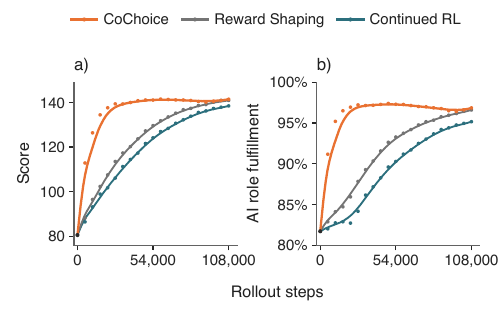}
    \caption{Team score and AI-role fulfillment during continued training.
    Points show means across ten training seeds, and curves show smoothed trends.
    CoChoice denotes the complete Reinforce condition.}
    \Description{Two panels show team score (a) and AI role fulfillment (b) over 108,000 rollout steps.
    A black point in each panel marks the common post-Revise starting value.
    Points and smoothed curves show CoChoice (Reinforce, orange), Reward Shaping (gray), and Continued RL (teal).
    CoChoice improves fastest in both panels.
    By the end, both baselines approach CoChoice's team score.
    Reward Shaping nearly reaches CoChoice's AI role fulfillment, while Continued RL ends below both.}
    \label{fig:supp-training}
\end{figure*}

\subsubsection{Continued Training with Human Guidance}
\label{app:CoChoiceVSRL}

We compared Reinforce with Continued RL, which used native environment rewards, and Reward Shaping, which combined these rewards with a guidance signal derived from pooled study feedback~\cite{knox2010combining}.
Ten training seeds per condition started from the same post-Revise checkpoint and received 108,000 rollout steps with matched optimizer-update budgets.
The comparison evaluates the complete Reinforce configuration under matched rollout and update budgets.
All conditions used the same actor-weight averaging procedure for evaluation.

Reinforce improved team score and AI-role fulfillment earlier than both baselines.
Across the first 54,000 rollout steps, mean time-averaged scores were 132.56 for Reinforce, 112.66 for Reward Shaping, and 111.09 for Continued RL; corresponding role fulfillment was 95.85\%, 88.47\%, and 87.71\%.

By 108,000 steps, mean scores reached 141.62, 140.70, and 139.00, respectively (Figure~\ref{fig:supp-training}).
Although both baselines approached Reinforce's final performance, Reinforce reached a team score of 130 after just 16,200 rollout steps, compared with 54,000 for Reward Shaping and 64,800 for Continued RL.
This demonstrates the benefit of retaining human guidance to accelerate subsequent adaptation.

We further evaluated Continued RL and Reward Shaping without initial Revise fitting of the Actor, World Model, and Critic.
After 108,000 steps, Continued RL and Reward Shaping without Revise achieved mean scores of 25.35 and 27.31, with role fulfillment of 22.97\% and 25.38\%.
Under this protocol, additional RL training and feedback-derived reward shaping did not recover comparable coordination without the initial corrections.
Together, these comparisons demonstrate the complementary contributions of Revise and Reinforce: Revise establishes targeted guidance for agent learning, while Reinforce retains that guidance to accelerate subsequent coordination.

\subsection{Cross-Domain Probe Implementations}
\label{app:cross-domain-probes}

\subsubsection{Ride-Hailing Repositioning}
\label{app:cross-domain-transportation}

The i-Rebalance probe examines where a ride-hailing vehicle should move to better match passenger demand (Figure~\ref{fig:irebalance-probe})~\cite{chen2024irebalance}.
The agent considers nine destinations in a local $3{\times}3$ neighborhood, including staying in place, based on predicted supply--demand gaps and the driver's preferred cruising areas.
For each of three displayed recommendations, the tree shows how likely the agent is to recommend that destination and how the driver might respond.
These responses are modeled using the driver's preference ranking, expected income, and likelihood of following the recommendation.
The resulting outcomes are evaluated by their effects on supply--demand balance and driver preference satisfaction.
Users can revise the recommended destination, the driver's preference ranking, or the predicted responses.

\subsubsection{Sepsis Treatment}
\label{app:cross-domain-medicine}

The retrospective sepsis probe examines treatment choices using de-identified intensive-care records from MIMIC-IV, selected through a proxy definition of sepsis~\cite{johnson2023mimiciv}.
Following the AI Clinician, it considers 25 treatment combinations formed by five levels of intravenous fluids and five levels of vasopressor support~\cite{komorowski2018ai}.
For a selected patient state at hour 12 (Figure~\ref{fig:mimic-probe}), the tree presents current vital signs and estimated mortality risk.
It compares three treatment alternatives by showing their selection probabilities, possible physiological changes over the following 24 hours, and the predicted likelihood of each trajectory.
Each trajectory includes predicted vital signs and an estimated mortality risk, allowing users to compare both the expected effects and values of alternative treatments.
Users can revise the treatment choice, the expected direction of a physiological change, or an outcome-risk estimate.

\begin{figure*}[t]
    \centering
    \begin{minipage}[b]{0.48\linewidth}
        \centering
        \includegraphics[width=\linewidth]{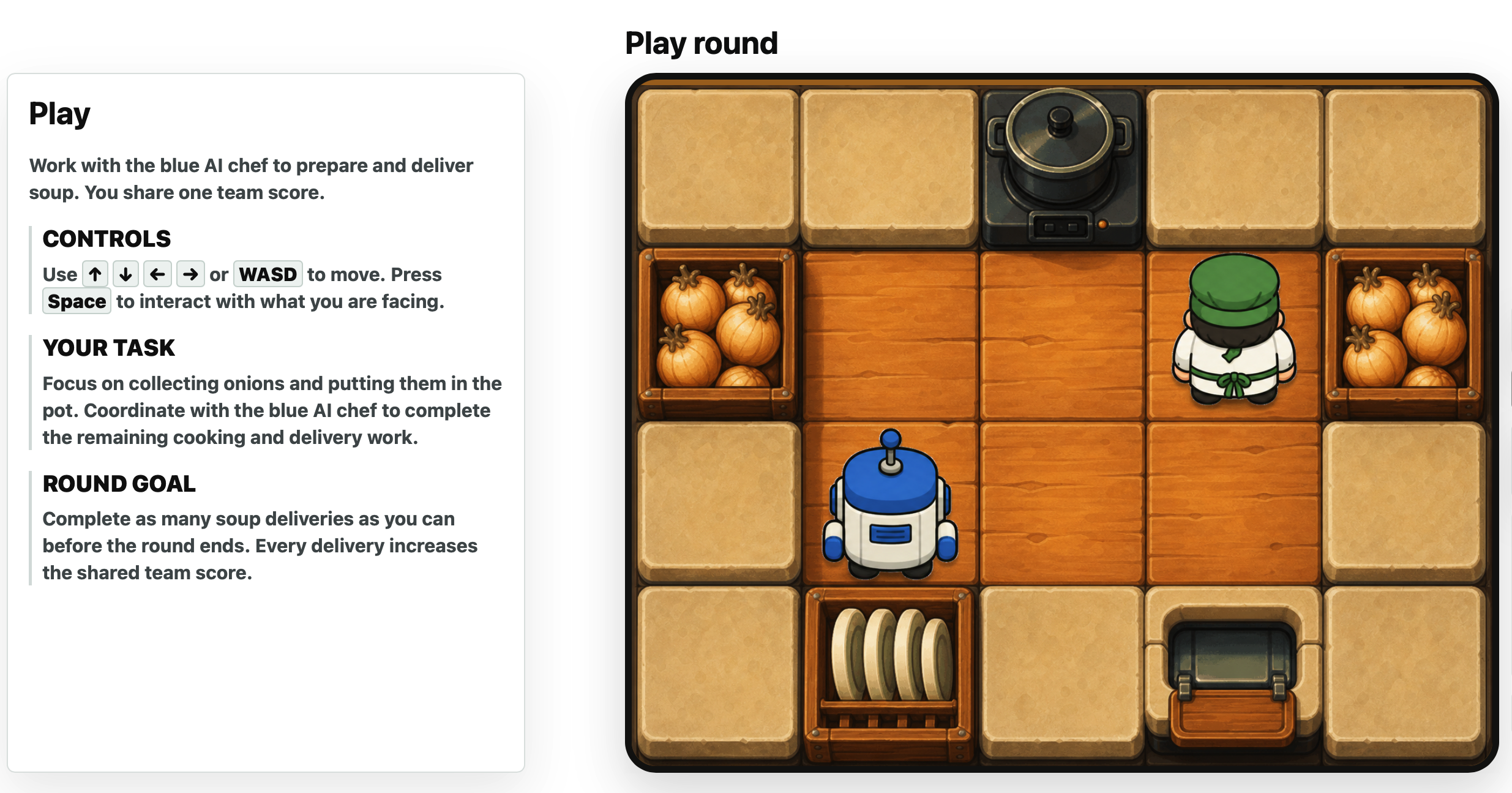}
        \par\textbf{(a) Play}
    \end{minipage}\hfill
    \begin{minipage}[b]{0.48\linewidth}
        \centering
        \includegraphics[width=\linewidth]{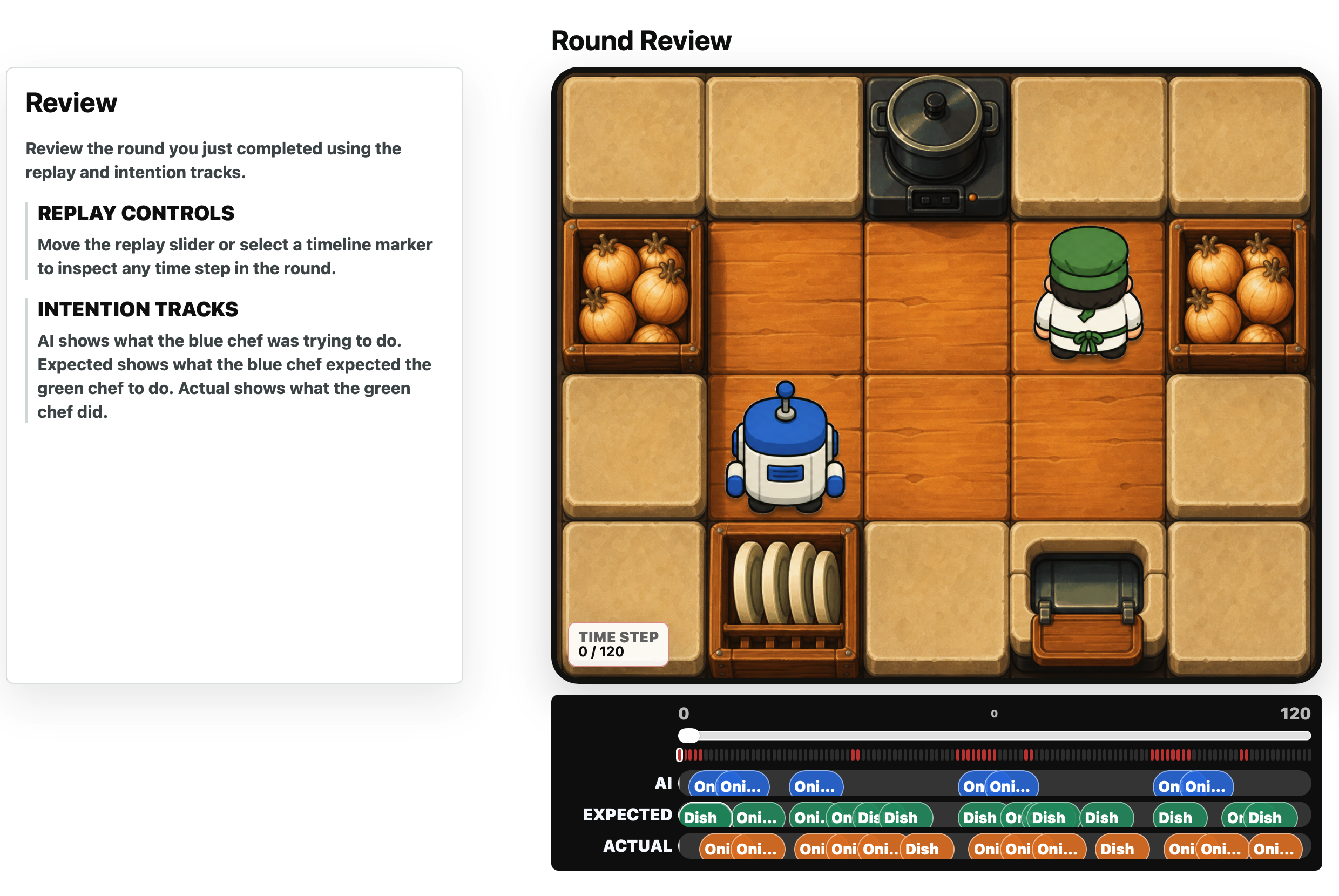}
        \par\textbf{(b) Review}
    \end{minipage}
    \caption{Participant-facing collaboration and review interfaces.
    Participants (a) played with the AI chef under their assigned role and (b) reviewed the completed round using the AI, expected-human, and actual-human intention tracks.}
    \Description{Two screenshots show the participant interface.
    The Play screen presents the Overcooked workspace, assigned task, controls, and shared objective.
    The Review screen presents a replay timeline with tracks for the AI's intention, its expected human intention, and the human's actual intention.}
    \label{fig:study-interface-play-review}
\end{figure*}

\subsubsection{Resource-Rational Reading}
\label{app:cross-domain-cognitive}

The resource-rational reading probe examines how a reader allocates attention across text, words, and individual letters.
It follows Bai et al.'s independently trained controllers, modeled as partially observable Markov decision processes, at three levels: text, sentence, and word~\cite{bai2026hierarchical}.
The text controller decides where to read next; the sentence controller determines whether to read, skip, or revisit words; and the word controller determines which letter regions to fixate or when to stop.
These controllers operate in a call-and-return hierarchy, balancing comprehension or recognition against the time and effort required for eye movements.

The displayed example (Figure~\ref{fig:hierarchical-reading-probe}) illustrates comprehension repair, in which the reader returns to earlier text to resolve uncertainty.
The model moves from sentence 2 (S2) back to sentence 1 (S1), selects the word \textit{eco-friendly}, and directs attention to its mid-left letter region.
The passage, controller hierarchy, and actions follow the source model.
The probe makes each controller's action probabilities, expected information states, and utilities available for inspection and revision.

\subsection{Summative Evaluation Interface}
\label{app:summative-interface}

\begin{figure*}[t]
    \centering
    \begin{minipage}[b]{0.48\linewidth}
        \centering
        \includegraphics[width=\linewidth]{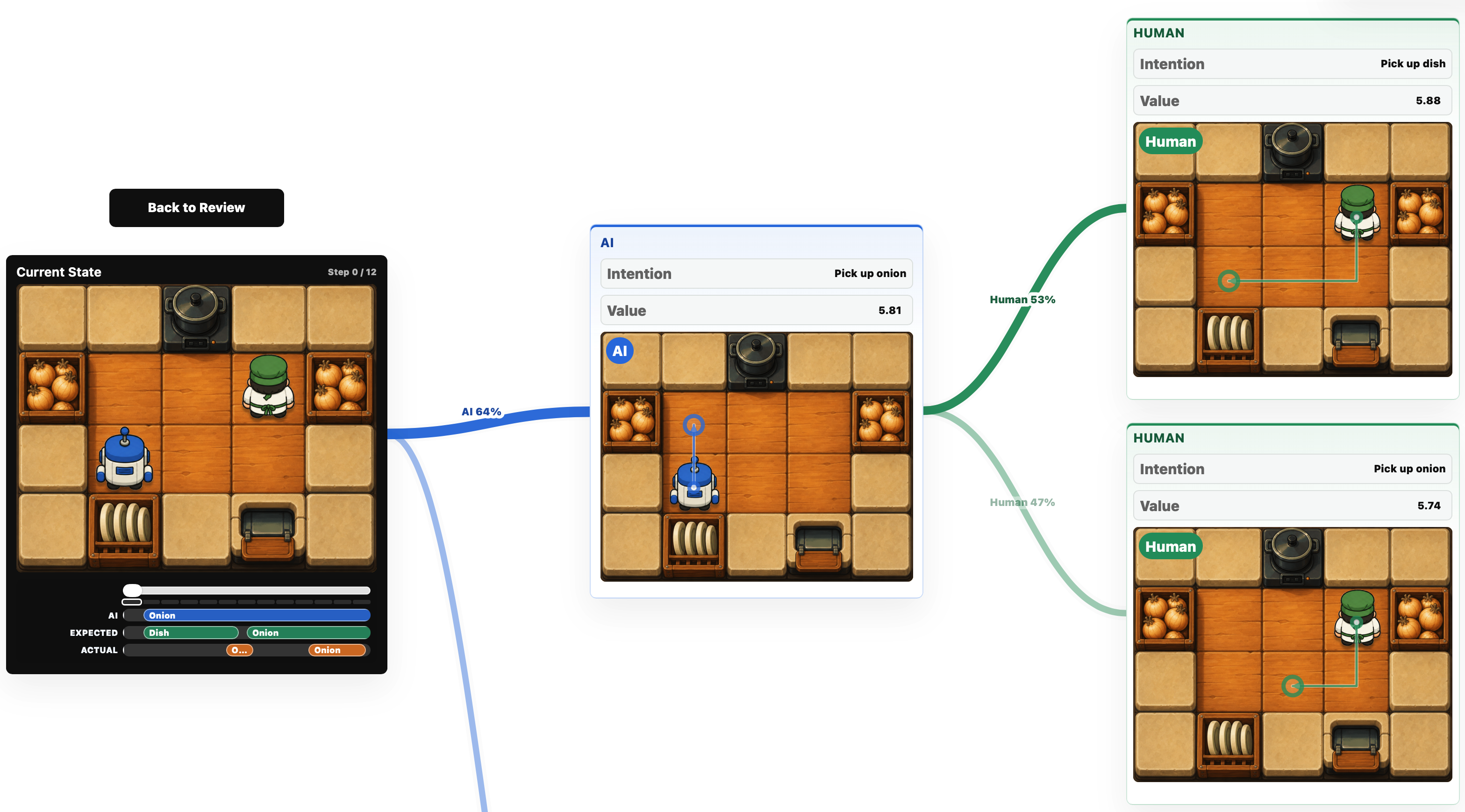}
        \par\textbf{(a) Explain}
    \end{minipage}\hfill
    \begin{minipage}[b]{0.48\linewidth}
        \centering
        \includegraphics[width=\linewidth]{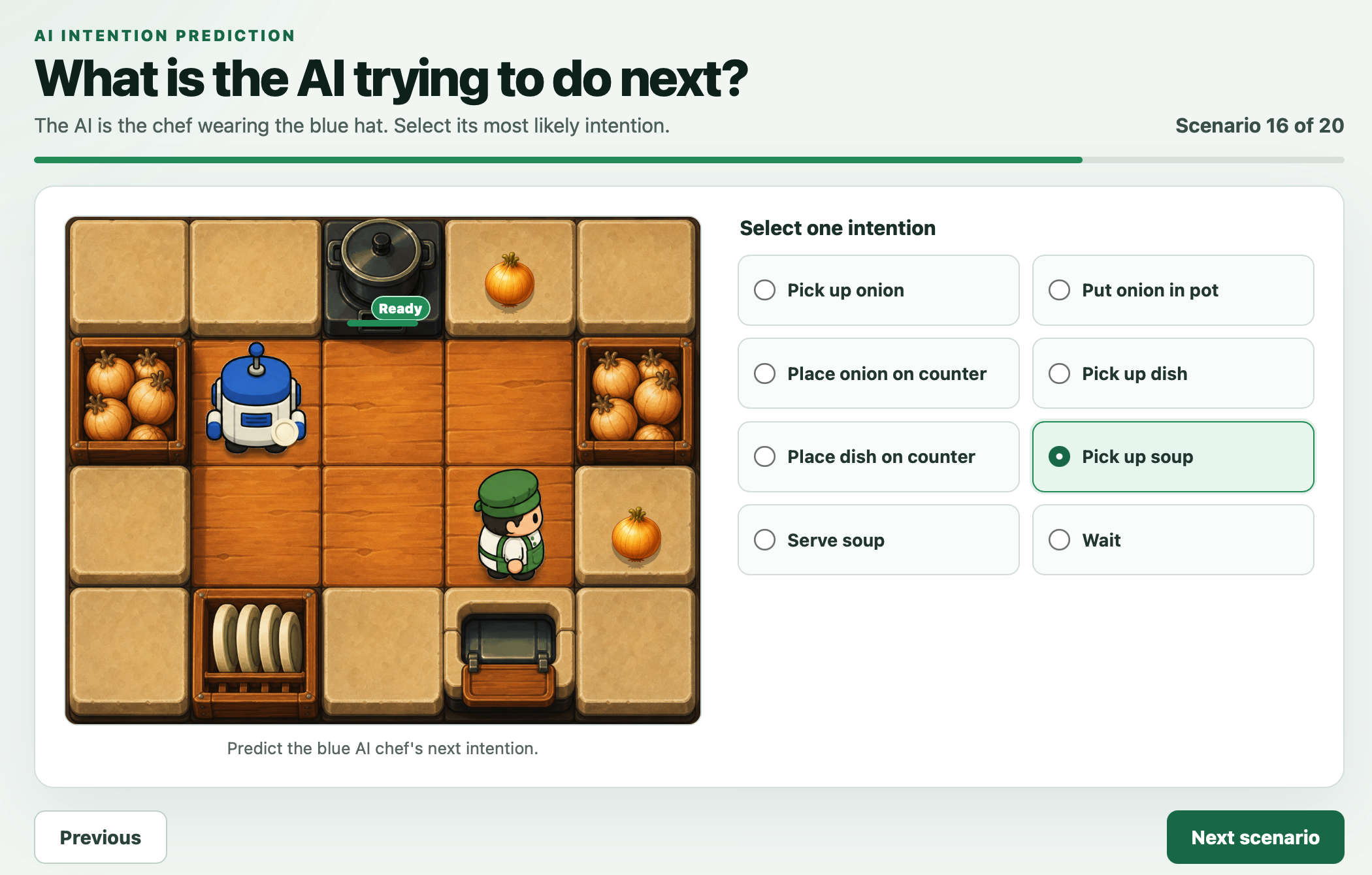}
        \par\textbf{(b) Test}
    \end{minipage}
    \caption{Participant-facing explanation and assessment interfaces.
    Participants (a) inspected the Markov decision tree and (b) predicted the AI's next intention across 20 assessment scenarios.}
    \Description{Two screenshots show the explanation and assessment interfaces.
    The Explain screen presents a Markov decision tree connecting the current state to AI intentions, conditional human intentions, probabilities, and values.
    The Test screen asks the participant to select the AI chef's most likely next intention for a displayed state.}
    \label{fig:study-interface-explain-test}
\end{figure*}

\begin{figure*}[t]
    \centering
    \begin{minipage}[b]{0.60\linewidth}
        \centering
        \includegraphics[width=\linewidth]{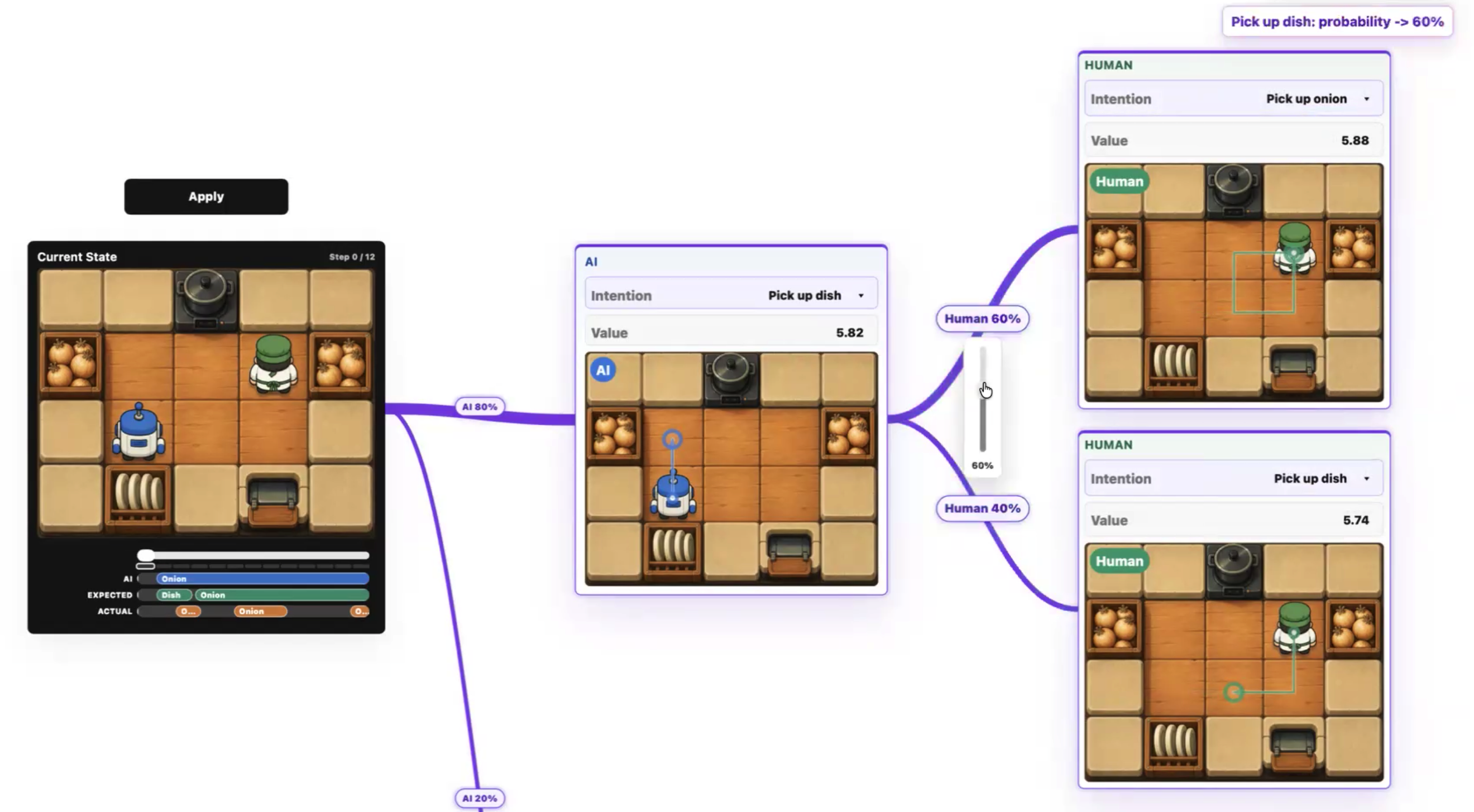}
        \par\textbf{(a) Editing}
    \end{minipage}\par
    \begin{minipage}[b]{0.60\linewidth}
        \centering
        \includegraphics[width=\linewidth]{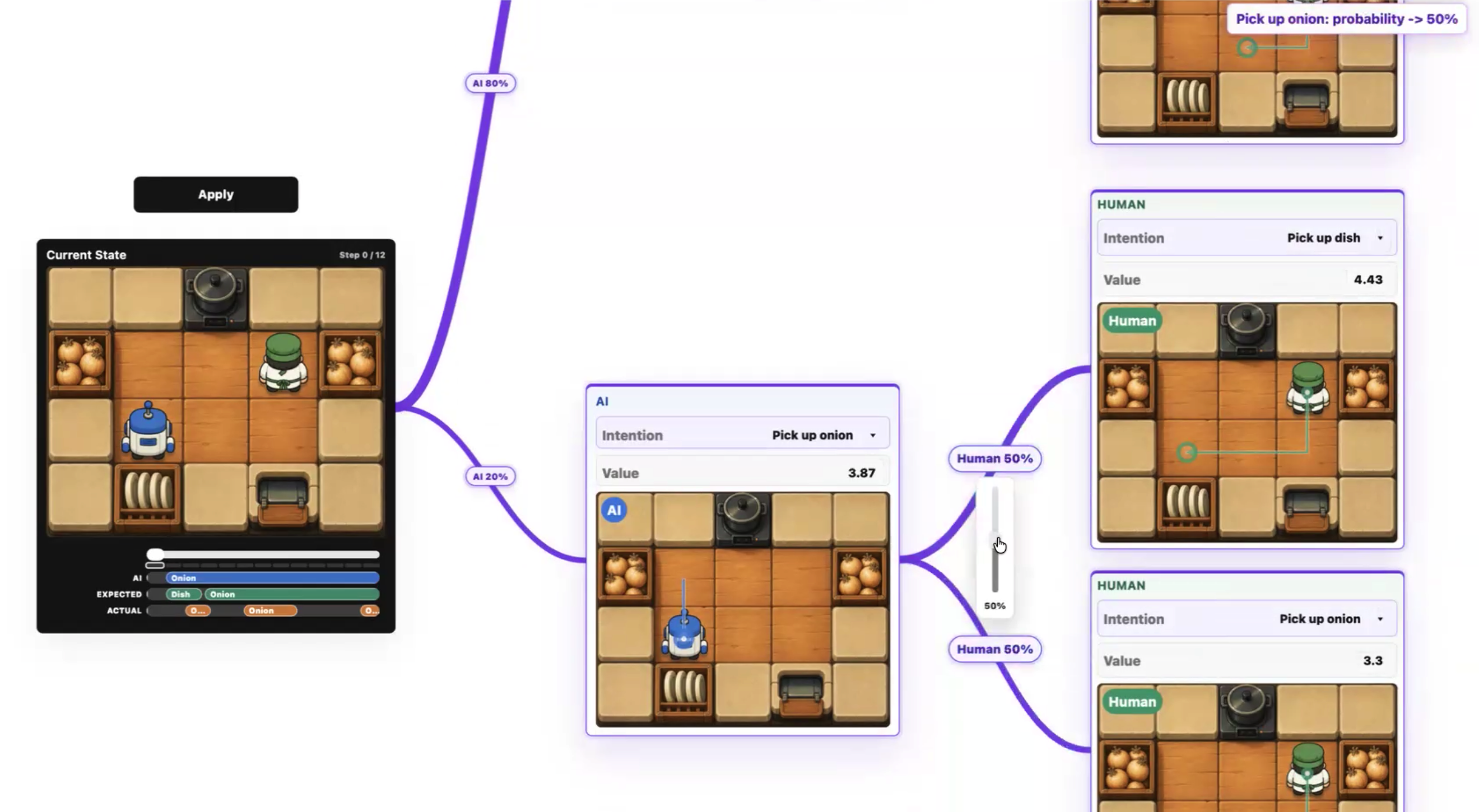}
        \par\textbf{(b) Edited result}
    \end{minipage}
    \caption{In-study editing example.
    (a) A participant changes a probability in the Markov decision tree.
    (b) The tree is reconstructed after the edit is applied.}
    \Description{Two screenshots show an in-study explanation edit and its result.
    The first shows a probability slider being changed in the Markov decision tree.
    The second shows the reconstructed tree after applying the edit.}
    \label{fig:study-interface-edit-example}
\end{figure*}

The participant-facing interface used the label \textit{Editable XRL} during the study.
The screenshots document the Play and Review stages (Figure~\ref{fig:study-interface-play-review}) and the Explain and Test stages (Figure~\ref{fig:study-interface-explain-test}).
Figure~\ref{fig:study-interface-edit-example} shows an in-study edit and the resulting explanation.

%TC:endignore
\end{document}